\documentclass[11pt,letterpaper]{article}
\usepackage[margin=0.9in]{geometry}
\usepackage[T1]{fontenc}
\usepackage{lmodern,microtype}
\usepackage{amsmath,amssymb,amsthm,mathtools,bm}
\usepackage{graphicx,booktabs,tabularx,array}
\usepackage{tikz,xcolor}
\usetikzlibrary{arrows.meta,positioning,calc,decorations.pathmorphing,patterns}
\usepackage[sort&compress,numbers]{natbib}
\usepackage[colorlinks=true,linkcolor=teal!55!black,citecolor=teal!55!black,urlcolor=blue!60!black]{hyperref}
\hypersetup{pdftitle={Reusing Stochastic Models: Path Experts, Their Interaction, and Competing Instantons},pdfauthor={Michael Chertkov}}
\newcommand*{\doi}[1]{doi:~\href{https://doi.org/#1}{\nolinkurl{#1}}}
\usepackage{enumitem}
\usepackage{fancyhdr}
\setlist{leftmargin=*,itemsep=2pt,topsep=3pt}\emergencystretch=1.5em
\definecolor{deep}{HTML}{17344B}\definecolor{aqua}{HTML}{008D92}\definecolor{rust}{HTML}{C46D34}\definecolor{slate}{HTML}{627587}
\newcommand{\dd}{\mathrm d}
\newcommand{\E}{\mathbb E}
\newcommand{\R}{\mathsf R}
\newcommand{\Pp}{\mathsf P}
\newcommand{\Q}{\mathsf Q}
\newcommand{\cL}{\mathcal L}
\newcommand{\cF}{\mathcal F}
\newcommand{\cS}{\mathcal S}
\newcommand{\bbR}{\mathbb R}
\newcommand{\KL}{D_{\mathrm{KL}}}
\newcommand{\CV}{\mathrm{CV}}
\newcommand{\ESS}{\mathrm{ESS}}
\newcommand{\norm}[1]{\left\lVert#1\right\rVert}
\newcommand{\bb}{\bm\beta}
\newtheorem{proposition}{Proposition}[section]
\newtheorem{lemma}[proposition]{Lemma}
\newtheorem{corollary}[proposition]{Corollary}
\theoremstyle{remark}\newtheorem{remark}[proposition]{Remark}
\theoremstyle{definition}\newtheorem{definition}[proposition]{Definition}

\title{\bfseries Reusing Stochastic Models:\\[3pt]
\Large Path Experts, Their Interaction, and Competing Instantons}
\author{Michael (Misha) Chertkov\\[-1pt]\small Graduate Interdisciplinary Program in Applied Mathematics\\ \small \& Department of Mathematics, University of Arizona, Tucson, AZ 85721, USA}
\date{December 2026}

\begin{document}
\maketitle
\begin{abstract}
Many stochastic systems come with several models of the same random dynamics, each built for a different purpose: a reduced model of one part of a molecular complex, a camera that resolves one part of a flow, a controller for a power grid. We ask whether such \emph{path experts} can be reused, without rebuilding them, to describe their combination and to find and sample its rare events. Comparing every expert with one shared reference turns composition into multiplication. The product is generated by a nominal stochastic differential equation with an explicit path weight, and its exact sampler factorizes into what the experts already know and a remainder that encodes only their interaction. Reusing the experts, we need to compute only their interaction. It vanishes for experts that act on independent noise, penalizes disagreement between overlapping views, and couples the experts when their objectives are fused. Rare events of the composition concentrate on competing minimum-action paths (instantons). Dressed with Gaussian fluctuations, the instantons estimate the probabilities, and exact weights make every estimate checkable.
 Three examples climb a ladder of what reuse leaves unsolved: a ligand leaving a receptor, a tracer behind a cylinder seen by two cameras, and transformer trips in a power grid after an AI-training burst. At the top of the ladder, an interaction makes a trip far rarer than under either expert alone. There we proceed in three steps: the instantons locate and price the trip, their Gaussian tubes make a guide, and sequential Monte Carlo twisted by the tubes samples it with exact weights.
\end{abstract}

{\small\tableofcontents}%
\clearpage

\section{Introduction}\label{sec:intro}
\subsection{The question}
Scientists and engineers rarely have a single model of a noisy system. A biophysicist may have a reduced kinetic model of a ligand leaving a binding pocket, and a separate reduced model of how the receptor changes shape~\citep{dror2012,bruce2018,leimkuhler2015}. A fluid dynamicist may have several measurement campaigns---particle-tracking cameras looking at overlapping parts of a flow~\citep{ouellette2006,chertkov2010}---each of which yields its own statistical model of how tracers move. A power-grid operator has a model of the uncontrolled generators and, separately, controllers that were designed to keep frequency close to nominal or line power flows below their limits~\citep{kundur1994,machowski2008}. Each of these models is a complete probabilistic prediction about \emph{histories}: it assigns a probability to every trajectory of the system. We call such a model a \emph{path expert}.

Path experts are expensive to build: a reduced kinetic model is distilled from large molecular simulations, a measured drift field is the outcome of an experimental campaign, a controller is the outcome of a design process. It is natural to ask whether they can be \emph{reused}: combined into a model that reflects all of them, and queried about events that none of them was designed for, without rebuilding anything. The most interesting queries concern rare events: an unbinding event that happens on the seconds time scale~\citep{copeland2006,wolf2020}, capture of a tracer near the center of a vortex behind a cylinder~\citep{haller2015}, a transformer trip after a burst of data-center load~\citep{chertkov2026gigawatts,chertkov2026completion}. The composed model must therefore also be \emph{sampled} efficiently in its tails.

\begin{figure}[tp]\centering
\resizebox{\linewidth}{!}{\input{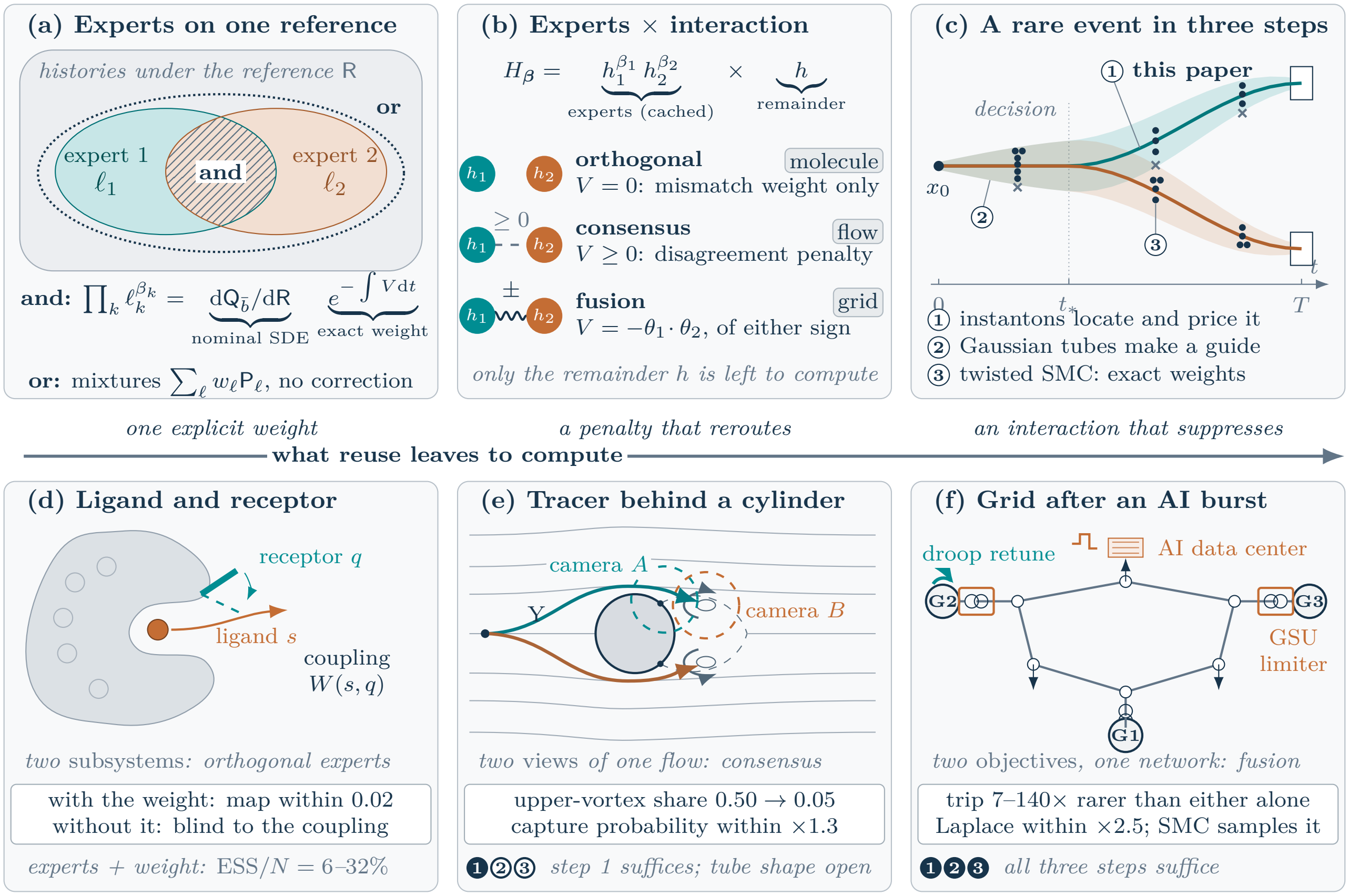}}
\caption{\textbf{Reusing path experts: three applications, one pipeline.} (a) Every expert $\Pp_k$ reweights one reference law $\R$ (the physical model) by $\ell_k=\dd\Pp_k/\dd\R$. \emph{And} multiplies the reweightings, which gives a nominal SDE with an explicit path weight; \emph{or} mixes them at no cost. (b) For experts of gradient type, the exact sampler of the product factorizes: the experts supply the one-body part, $\prod_kh_k^{\beta_k}$, and only the connected remainder $h$ is left to compute. It is trivial ($h=1$) for orthogonal experts without a query. A non-negative disagreement penalty drives it for consensus, and a pairwise interaction of either sign drives it for fusion. (c) Rare events of the product. Competing instantons share a trunk and branch at a decision time. They locate and price the event (step 1, the subject of this paper). Gaussian tubes dress them into a guide (step 2); sequential Monte Carlo (SMC) twisted by the tubes samples it with exact weights (step 3). Schematic. (d--f) Three demonstrations on a ladder of what reuse leaves to compute: one explicit weight, a penalty that reroutes rare captures, and an interaction that makes a transformer trip $7$--$140$ times rarer than under either correction. Filled circles mark which of steps 1--3 suffice; in (d) no backward function is needed, and the experts with the weight sample the event directly.}
\label{fig:overview}
\end{figure}

This paper gives one answer, sketched in Fig.~\ref{fig:overview}. All experts are compared with one shared \emph{reference} (the physical system without any of the added information), and the combination multiplies their likelihood ratios relative to that reference. The answer has three parts, each of which we try to make accessible to readers from physics, applied mathematics, control and machine learning.
\begin{enumerate}[label=(\roman*)]
\item \textbf{What the combination is.} The product of likelihood ratios is a well-defined law on trajectories. When all models share the same noise, it is generated by a \emph{nominal} stochastic differential equation (SDE) together with an explicit weight on each trajectory. The drift of the nominal SDE is the reference drift plus the weighted sum of the experts' drift changes. Adding the drifts alone is not enough: the weight corrects for double counting.

\item \textbf{How to sample it exactly.} The law is also generated, without any weight, by a single guided SDE: a Doob transform. Its guidance requires one scalar ``backward'' function. Computing it is in general as hard as the original problem. However, most of that function is already known when the experts are themselves optimal steerings of the reference. It is the product of the experts' own backward functions, times a remainder that encodes only how the experts \emph{interact}. In the language of statistical physics the backward function is a partition function of the future: the experts supply the one-body part of its logarithm, and only the connected remainder is left to compute. Mixing alternatives (``or'') needs no backward solve at all. Only multiplying requirements (``and'') has a price.

\item \textbf{How to sample it in practice.} When noise is weak, the composed law concentrates on a few competing minimum-action paths (instantons). Dressing \emph{all} of them with fluctuations, and attaching exact weights to every sample, gives a sampler that is unbiased whatever the quality of the dressing. How efficient the dressing is depends on the problem, and we show where it is and where it is not. The instanton picture is predictive when a large parameter multiplies the whole log-weight of a trajectory. Weak noise is one instance of such a parameter. Rarity alone is not enough. At significant noise, and for events that are rare because of the composition itself,
the instantons still locate the competing routes. A Gaussian (Laplace) dressing around
them then prices the event to within a factor of about $1.3$ in the flow and $2.5$ in
the grid, and exact importance weights remove the rest
(Secs.~\ref{sec:finite-dressing}, \ref{sec:eflow} and~\ref{sec:egrid}).
Sampling the event takes three steps: (1) instantons locate and price it, (2) tubes
dress them into a guide, and (3) sequential Monte Carlo (SMC) corrects the guide with exact
weights. This paper develops step~1 in full. For steps~2 and~3, Gaussian tubes
used as twisting functions of the SMC sampler work as they are in the grid
example. In the cylinder flow they need a tube that follows the shape of the route around the cylinder. What sets the shape of the tube is the geometry of the routes,
not the field of application.

\end{enumerate}

The product of path experts should not be confused with the product of experts of Hinton~\citep{hinton2002}. In generative modeling, the latter is used to compose pretrained diffusion models~\citep{du2023,skreta2025,skreta2025superdiff,he2026rne}. For example, the Feynman--Kac correctors of Skreta et al.~\citep{skreta2025} sample a product of data densities. There, each expert is a density of the data, and the diffusion time is artificial. It only connects a simple noise distribution to the target, and only the endpoint of a path matters. Here, each expert is a law of complete trajectories, and time is the physical time of the system. The paths themselves are the object of interest, and the rare events we sample happen along them.

\subsection{Three motivating problems in plain terms}
\paragraph{(I) A ligand leaving a receptor that changes shape.} A small molecule sits in a protein pocket, and the protein switches between an active and an inactive shape~\citep{monod1965,boehr2009}. The two motions are coupled: a bound ligand stabilizes the active shape, and the inactive shape partly closes the exit. One reduced model describes the ligand alone, another the receptor alone. We ask how to reuse both to sample the rare joint event ``ligand gone \emph{and} receptor inactive'' in the coupled system, and in which order the two steps happen: does the receptor switch while the ligand is still inside, or does the ligand leave first? Each model alone has its own timing; the order depends on the coupling, which neither model sees.

\paragraph{(II) A tracer behind a cylinder.} Steady flow past a circular cylinder at low Reynolds number leaves the surface at two separation points on the rear half and forms two attached vortices behind it~\citep{taneda1956,coutanceau1977}. Two separation streamlines run from the separation points to a closure point on the axis behind the vortices and enclose them. A tracer released upstream on the center line passes over or under the cylinder and is carried downstream past the vortices. The tracer is rarely found near the center of one of the vortices at a given time, because fluctuations must carry it across a separation streamline~\citep[Ch.~8]{freidlin2012}. The fluctuations are proportional to the local flow speed, with a small floor. They are therefore weakest where the flow is slow: at the stagnation and separation points and in the vortex cores. Two cameras observe the wake, each giving its own velocity field~\citep{adrian2005}: camera $A$ watches the flow leaving the cylinder at the separation points, camera $B$ the vortices. The two fields disagree where their views meet: in the upper shear layer, between the upper separation point and the upper vortex.
We ask how to merge the two views without counting the shared physics twice. We also ask which routes carry a tracer into the vortices, and how the disagreement redistributes them.

\paragraph{(III) A power grid after an AI-training burst.} In the standard Western Systems Coordinating Council (WSCC) nine-bus system~\citep{anderson2003,sauer1998}, three generators feed three load buses through generator step-up (GSU) transformers and six lines. One load bus hosts an AI data center. Its power draw jumps when a training job synchronizes and then fluctuates strongly~\citep{choukse2025,ko2026,chertkov2026gigawatts,chertkov2026completion}. All generators already run a preset governor droop~\citep{kundur1994}. The operator has two emergency corrections designed separately: a droop retune at the generator electrically closest to the data center, and a limiter that pushes back when a GSU transformer approaches its rating. Each correction defines a random law for the post-burst grid. We ask what histories are favored by \emph{both}, how rare a transformer trip becomes under the combination, and through which transformer and which sequence of fluctuations such trips happen. A trip turns out to be rarer under the combination than under either correction alone, by factors of $7$ to $140$.

\subsection{Contributions}
\begin{enumerate}[label=\arabic*.]
\item A self-contained formulation of reference-based composition of SDE experts (Sec.~\ref{sec:compose}). It separates three operations: \emph{fusion} of independent requirements (``and''), \emph{consensus} of overlapping predictors, and \emph{mixture} of alternatives (``or''). It gives the exact correction that each operation requires. The mixture needs none.

\item An \emph{implied-objective} lemma: any drift change of gradient type is exactly a reweighting of the reference by a terminal preference and a running potential, both computable from the drift alone. For droop control in a swing equation the implied objective is explicit (Lemma~\ref{lem:implied}, Eq.~\eqref{eq:droop-implied}).

\item An \emph{interaction factorization} of the composed backward function (Proposition~\ref{prop:factor}): the experts supply its one-body part, and only the connected remainder is left to compute. The remainder is trivial for orthogonal experts and for correction potentials that are boundary terms, and otherwise comes with a computable bound and an exact residual weight.

\item A weak-noise picture of composition (telescoping actions, competing and branching instantons, switching surfaces) and a sampler that dresses all competing instantons with exact weights. The sampler is unbiased by construction. At finite noise, we test when its Gaussian dressing, computed by a discrete-time Riccati recursion, prices the event and when sequential Monte Carlo twisted by the dressed instantons samples it. We also give a diagnostic of how late steering may start (Sec.~\ref{sec:sampling} and Appendix~\ref{app:floor}).

\item Three minimal physical demonstrations from different fields, each checked against an independent answer (a grid oracle or a large brute-force ensemble), negative results included (Sec.~\ref{sec:experiments}). They form a ladder in what the reused experts leave unsolved. The first rung is one explicit weight (ligand and receptor). The second rung is a disagreement penalty that reroutes rare events at significant noise (cylinder). The top rung, again at significant noise, is an interaction that makes a transformer trip $7$--$140$ times rarer than under either correction and nearly empties the composed law (grid). There the dressed instantons price the trip to within a factor of $2.5$ and, as twisting functions of a sequential Monte Carlo sampler, sample it.
\end{enumerate}
Code and data that reproduce every figure and table are available at \url{https://github.com/mchertkov/InstantonPathExpert}.

\paragraph{How to read this paper.} Section~\ref{sec:background} is a primer on random trajectories, likelihood ratios between SDEs, optimal steering, and instantons; readers familiar with path-integral control or Freidlin--Wentzell theory may skim it, and Table~\ref{tab:dictionary} gives a dictionary across communities. Section~\ref{sec:compose} contains the composition theory, Sec.~\ref{sec:sampling} the sampling theory, Sec.~\ref{sec:demos} the three models with their physical background, Sec.~\ref{sec:experiments} the experiments, and Sec.~\ref{sec:discussion} the relation to prior work and the limits of what we claim. Proofs are collected in Appendices~\ref{app:algebra}--\ref{app:floor}; numerical methods and parameters are in Appendix~\ref{app:numerics}.

\section{Background: random paths, likelihood ratios, and optimal steering}\label{sec:background}
\subsection{An SDE generates random paths}
We describe the state of a system by a vector $X_t\in\bbR^d$ that evolves according to the following stochastic differential equation (SDE)
\begin{equation}\label{eq:ref}
\dd X_t=b_0(t,X_t)\,\dd t+\sigma(t,X_t)\,\dd W_t,\qquad X_0=x_0,\qquad a:=\sigma\sigma^\top,
\end{equation}
where $b_0$ is the deterministic drift (forces, advection, control), $W_t$ is a vector of independent Brownian motions, and $a$ is the diffusion matrix. On a computer one advances by small steps $\Delta t$,
\begin{equation}\label{eq:euler}
X_{n+1}=X_n+b_0(t_n,X_n)\Delta t+\sigma(t_n,X_n)\sqrt{\Delta t}\,\xi_n,\qquad \xi_n\sim\mathcal N(0,I),
\end{equation}
so a whole trajectory $x_0,x_1,\dots,x_N$ has probability density equal to the product of Gaussian transition densities $K_0(x_{n+1}|x_n)$. This product, in the limit $\Delta t\to0$, is the familiar \emph{path integral} of statistical physics. We call the law of the whole trajectory generated by Eq.~\eqref{eq:ref} the \emph{reference} law $\R$. In the three examples it is the physically coupled ligand--receptor kinetics, the tracer advected by the mean flow, and the grid with its preset droop after the load burst. In the flow example the reference cancels from the cameras' consensus (Remark~\ref{rem:local}).

\subsection{Comparing two models with the same noise}
Suppose a second model has the same noise but a different drift, $b_k=b_0+\sigma\theta_k$. The vector $\theta_k$ measures the drift change in units of the noise. The ratio of the two step densities along a trajectory is
\[
\frac{K_k(x_{n+1}|x_n)}{K_0(x_{n+1}|x_n)}
=\exp\Big[\theta_k^\top\xi_n\sqrt{\Delta t}-\tfrac12\norm{\theta_k}^2\Delta t\Big],
\]
a direct consequence of completing the square in the Gaussian. Multiplying over steps and letting $\Delta t\to0$ gives the likelihood ratio of whole trajectories (Girsanov's theorem~\citep{oksendal2003})
\begin{equation}\label{eq:girsanov}
\ell_k[X]:=\frac{\dd\Pp_k}{\dd\R}[X]=\exp\Big[\int_0^T\theta_k^\top\dd W_t-\frac12\int_0^T\norm{\theta_k}^2\dd t\Big].
\end{equation}
Here $\Pp_k$ is the law of trajectories of Eq.~\eqref{eq:ref} with the drift $b_0$ replaced by $b_k$. Informally, $\R(\dd X)$ and $\Pp_k(\dd X)$ are the probabilities that a trajectory of the reference SDE and of the expert's SDE, respectively, stays inside a thin tube $\dd X$ around a given path $X$. The likelihood ratio $\frac{\dd\Pp_k}{\dd\R}[X]$ is the limit of $\Pp_k(\dd X)/\R(\dd X)$ as the tube shrinks to the path. In probability theory it is called the Radon--Nikodym derivative of $\Pp_k$ with respect to $\R$. Two practical facts follow. First, $\ell_k$ can be evaluated along any observed trajectory from the drifts alone, since $\sigma\,\dd W_t=\dd X_t-b_0\,\dd t$. Second, if two models had \emph{different} noise matrices, the ratio of step densities would blow up as $\Delta t\to0$: such models are mutually singular in continuous time. Throughout the main text the experts share the reference noise; Appendix~\ref{app:discrete} explains what survives otherwise.

\subsection{Reweighting paths and steering them optimally}\label{sec:doob-primer}
Many questions about a random system amount to reweighting its trajectories: emphasize those that end in a target set, or that spend little time in a dangerous region. A general reweighting has the form
\begin{equation}\label{eq:fk-tilt}
\Pp^g(\dd X)=\frac{1}{Z}\,g(X_T)\exp\Big[-\int_0^TV(t,X_t)\,\dd t\Big]\,\R(\dd X),
\end{equation}
with a terminal preference $g>0$ and a running potential $V$. Two objects make Eq.~\eqref{eq:fk-tilt} tractable.

The first is the \emph{backward function}, or ``value-to-go'',
\begin{equation}\label{eq:h-def}
h(t,x)=\E^{t,x}_{\R}\Big[g(X_T)\,e^{-\int_t^TV(s,X_s)\dd s}\Big],
\end{equation}
the expected future weight of a trajectory currently at $x$. By the Feynman--Kac formula it solves the linear backward equation~\citep{delmoral2004}
\begin{equation}\label{eq:fk-pde}
\partial_th+b_0\cdot\nabla h+\tfrac12a:\nabla^2h-Vh=0,\qquad h(T,\cdot)=g,
\end{equation}
and $Z=h(0,x_0)$. The second object is the \emph{Doob transform}~\citep{doob1957,chetrite2015}: the reweighted law~\eqref{eq:fk-tilt} is exactly the law of the guided SDE
\begin{equation}\label{eq:doob-primer}
\dd X_t=\big[b_0+a\nabla\log h\big](t,X_t)\,\dd t+\sigma\,\dd W_t .
\end{equation}
No weights are needed: every trajectory of Eq.~\eqref{eq:doob-primer} is a correctly distributed sample. In control language, $-\log h$ is the optimal cost-to-go of a problem with quadratic control cost and state cost $V$, and the extra drift $a\nabla\log h$ is the optimal feedback control; that the Hamilton--Jacobi--Bellman equation becomes linear after the substitution $h=e^{-\text{cost}}$ is the observation behind path-integral and linearly solvable control~\citep{kappen2005,todorov2009}. The same object appears in statistics as the optimal importance-sampling proposal, and in variational form:
\begin{equation}\label{eq:gibbs}
-\log Z=\min_{\Pp}\Big\{\E_\Pp\Big[\int_0^TV\,\dd t-\log g(X_T)\Big]+\KL(\Pp\|\R)\Big\},
\end{equation}
with the minimum attained by $\Pp^g$ (Appendix~\ref{app:doob}).

\paragraph{Why sampling is still hard.} Equation~\eqref{eq:doob-primer} is exact but needs $\nabla\log h$ everywhere the process may go, i.e.\ the solution of a partial differential equation in $d$ dimensions. In practice one uses an approximation $\widehat h$; the samples then carry weights, and the quality of the sampler is measured by the spread of these weights, conveniently summarized by the squared coefficient of variation $\CV^2$ or the effective sample size $\ESS/N=1/(1+\CV^2)$.

\subsection{Weak noise and beyond: instantons and why one must sample around them}\label{sec:beyond}
When the noise is weak, $\sigma=\sqrt\varepsilon\,\sigma_0$, the probability of a trajectory $x(t)$ behaves as $\exp(-\cS[x]/\varepsilon)$ with the Freidlin--Wentzell action~\citep{freidlin2012}
\begin{equation}\label{eq:fw}
\cS_0[x]=\frac12\int_0^T\norm{\dot x-b_0(t,x)}^2_{a_0^{-1}}\,\dd t,\qquad \norm{z}^2_A=z^\top Az .
\end{equation}
Rare events then happen along the minimizers of $\cS_0$ subject to the event constraint: the \emph{instantons}, or optimal fluctuations~\citep{grafke2019,grafke2015}. Often there are several local minimizers---distinct physical routes---whose actions compete. Instantons are the skeleton of the rare-event ensemble, not the ensemble itself: probabilities require fluctuation prefactors around each instanton~\citep{grafke2024}, and samplers built on a single route can be inefficient or biased~\citep{glasserman1997,dupuis2007,vandeneijnden2012}. \emph{Dressing} an instanton means sampling the stochastic tube around it with exact weights.

\paragraph{Beyond weak noise.} Nothing in the instanton construction requires the noise to be small; it requires a large parameter. In statistical hydrodynamics the instanton (saddle point plus fluctuations) was introduced precisely for problems without small noise~\citep{falkovich1996,chertkov1997}. There the large parameter is the order of a moment or the size of a fluctuation in the far tail of a non-Gaussian distribution. The essential point is that this parameter multiplies the whole exponent. This concentrates the path measure on the saddle and makes Gaussian fluctuations the leading correction.
 The rarity of the event, $-\log Z$, is a symptom of such a parameter, not a substitute for it: an event can also be rare because many moderate, nearly equivalent histories each carry a small weight, and then no single saddle dominates.
When the event is rare because the noise is weak, the leading-order action $\cS/\varepsilon$ dominates and the instanton alone predicts which route wins. The noise can also be significant while the event is still rare, for instance because a composition of experts suppresses it. The instanton then still marks where the probability flows, but the fluctuation contribution is of the same order as the action. Two consequences shape the rest of the paper. First, an estimate of $Z$ needs at least a Gaussian dressing of each instanton (Sec.~\ref{sec:finite-dressing}). In both of our significant-noise experiments the bare action misses $\log Z$ by $1.6$--$3.6$ units. In the flow, almost all of this gap is the volume of the fixed target window. The Laplace estimate comes within $0.3$ (flow) and $0.9$ (grid, baseline noise $s=1$) of $\log Z$ (Secs.~\ref{sec:eflow} and~\ref{sec:egrid}).

 Second, Gaussian dressing is accurate only asymptotically. At finite noise it is an approximation whose error is not known in advance, and exact importance weights turn it into a certified answer.

\begin{table}[t]\centering\small
\begin{tabularx}{\linewidth}{@{}>{\raggedright\arraybackslash}p{.22\linewidth}>{\raggedright\arraybackslash}X>{\raggedright\arraybackslash}X>{\raggedright\arraybackslash}X@{}}\toprule
\textbf{This paper} & \textbf{Statistical physics} & \textbf{Stochastic control} & \textbf{Statistics / ML}\\\midrule
reference law $\R$ & unperturbed path integral & uncontrolled dynamics & base model, prior\\
likelihood ratio $\dd\Pp_k/\dd\R$ & Onsager--Machlup / Girsanov weight & cost of a control & density ratio, guidance\\
backward function $h$ & partition function of the future & $e^{-\text{cost-to-go}}$ & value function, ``twist''\\
Doob drift $a\nabla\log h$ & optimally conditioned dynamics & optimal feedback & optimal proposal, score of a tilt\\
running potential $V$ & Feynman--Kac potential & state cost & log-likelihood rate\\
instanton & optimal fluctuation, saddle point & optimal open-loop path & MAP trajectory\\
dressing & Gaussian fluctuations around a saddle & LQ feedback around a path & local importance sampler\\
\bottomrule\end{tabularx}
\caption{\textbf{A dictionary.} The same objects under different names.}\label{tab:dictionary}
\end{table}

\section{Composing path experts}\label{sec:compose}
Multiplying the experts' likelihood ratios relative to one reference gives a nominal SDE with an explicit weight (Sec.~\ref{sec:nominal}), and the exact sampler of the product is the experts' own backward functions times a remainder that encodes their interaction (Sec.~\ref{sec:interaction}). This section derives both and says when the interaction vanishes.

\subsection{Definition and a one-step picture}
We are given the reference~\eqref{eq:ref} and $K$ experts with drifts $b_k=b_0+\sigma\theta_k$ and the same noise. What is reused at query time is the set of drift functions $b_k(t,x)$ (or, equivalently, the shifts $\theta_k$); the objectives, data or simulations that produced them need not be available. We may add a new query $C[X]\ge0$, for example $C=g(X_T)e^{-\int U\dd t}$.

\begin{figure}[t]\centering
\includegraphics[width=0.92\linewidth]{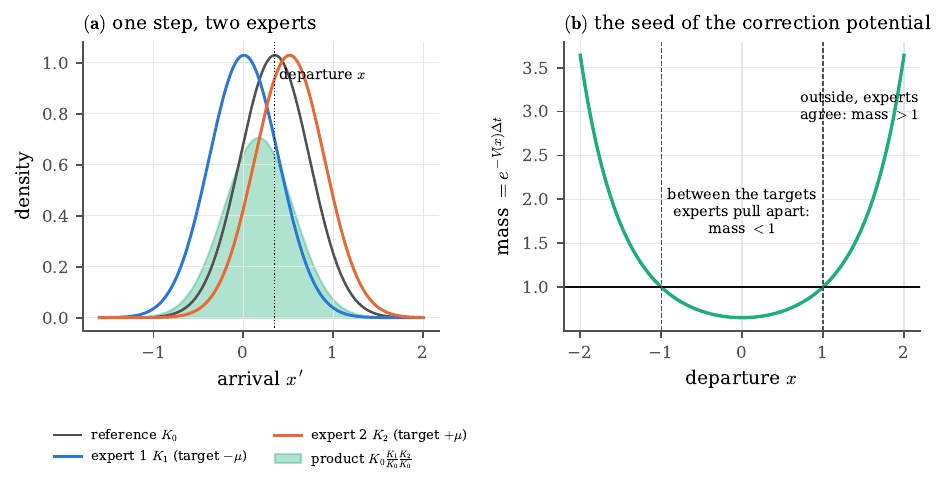}
\caption{\textbf{One step of a product of experts.} (a) From a departure state $x$, the reference and two experts (pulling toward $\mp\mu$) propose Gaussian steps; their reference-based product (shaded) is a Gaussian centered at the summed drift. (b) Its mass, as a function of the departure state, equals $e^{-V(x)\Delta t}$: below one where the experts pull apart, above one where they agree. This is the correction potential of Eq.~\eqref{eq:mainfactor} in its discrete form.}
\label{fig:onestep}
\end{figure}

\begin{definition}[Reference-based product of path experts]
For exponents $\beta_k\ge0$,
\begin{equation}\label{eq:core}
\frac{\dd\Pp^\star_{\bb}}{\dd\R}[X]=\frac{C[X]}{Z_{\bb}}\prod_{k=1}^K\ell_k[X]^{\beta_k},\qquad
Z_{\bb}=\E_\R\Big[C\prod_k\ell_k^{\beta_k}\Big],
\end{equation}
whenever $0<Z_{\bb}<\infty$.
\end{definition}
$Z_{\bb}$ is a normalizer, not a probability. When the query is an event, $C=g$ with $g$ an indicator or a soft indicator, the probability of the event under the composed law (the law with $C\equiv1$) is the ratio $Z_{\bb}[g]/Z_{\bb}[1]$, where $Z_{\bb}[1]=\E_\R\prod_k\ell_k^{\beta_k}$ measures how compatible the experts are (Sec.~\ref{sec:semantics}) and is not one in general.
It is instructive to look at a single Euler step (Fig.~\ref{fig:onestep}). Each expert proposes a Gaussian step from the current state; the product $K_0\prod_k(K_k/K_0)^{\beta_k}$ scores a proposed displacement by all experts at once. Completing the square shows that this product is again a Gaussian, centered at the step of the \emph{summed} drift $b_0+\sum_k\beta_k(b_k-b_0)$, but its total mass is not one: it depends on the departure state. That state-dependent mass is the seed of the correction potential below, and it is exactly what a naive ``add the drifts and renormalize each step'' scheme throws away. Because the masses multiply along the trajectory, even two consecutive steps require a backward normalization (Appendix~\ref{app:discrete}).

\subsection{Three ways to combine experts}\label{sec:semantics}
The exponents carry meaning, and it is important not to confuse three operations.
\begin{enumerate}[label=\textit{(\alph*)}]
\item \textbf{Fusion (``and'').} If each expert is a reweighting of the reference, $\Pp_k\propto L_k[X]\,\R$, then $\bb=(1,\dots,1)$ gives $\Pp^\star\propto C\,L_1\cdots L_K\,\R$: every requirement is imposed, and the reference is counted once, as in a factor graph. Here $Z_{(1,1)}=\E_\R[L_1L_2]/(\E_\R L_1\E_\R L_2)$ measures the compatibility of two requirements: it exceeds one when they are positively correlated under the reference and falls below one when they compete.
\item \textbf{Consensus.} If $\sum_k\beta_k=1$ and $C\equiv1$, the reference cancels and $\Pp^\star\propto\prod_k(\dd\Pp_k)^{\beta_k}$ is the logarithmic opinion pool of the experts~\citep{genest1986,hinton2002}; equivalently it minimizes $\sum_k\beta_k\KL(\Q\|\Pp_k)$, with minimum $-\log Z_{\bb}$. It suppresses histories on which the experts disagree. This is the right operation for several models of the \emph{same} physics. The exponents may depend on state (Remark~\ref{rem:local}), which lets each expert be trusted only where it is valid.
\item \textbf{Mixture (``or'').} Alternatives---distinct physical routes, or distinct scenarios---are combined by mixing, $\Pp_{\rm or}=\sum_\ell w_\ell\Pp_\ell$, not by multiplying. A mixture of SDE laws with common noise is generated exactly, and without any backward solve, by the drift
\begin{equation}\label{eq:or}
b_{\rm or}=b_0+\sigma\sum_\ell\pi_\ell(t)\,\theta_\ell(t,X_t),\qquad \pi_\ell(t)\propto w_\ell\,\ell_\ell(t),
\end{equation}
where $\ell_\ell(t)$ is the running likelihood ratio~\eqref{eq:girsanov} up to time $t$: the posterior probability of alternative $\ell$ given the path so far (Appendix~\ref{app:proofs}). When the experts are Doob transforms of a common reference with a common running potential, $\pi_\ell\propto w_\ell h_\ell(t,x)/h_\ell(0,x_0)$ and Eq.~\eqref{eq:or} is the compositionality of linearly solvable control~\citep{todorov2009}; a generative-model analogue is~\citep{skreta2025superdiff}.
\end{enumerate}
In short: \emph{or is free; and is what the rest of this paper pays for.} (Free given the alternatives' running likelihoods; an \emph{or} of query targets, $g=\sum_\ell g_\ell$, still needs each target's backward function.) Fusion and consensus belong to one family indexed by $\bb$, which we discuss in Sec.~\ref{sec:family}.

\subsection{From expert drifts to a nominal SDE and a correction potential}\label{sec:nominal}
Define the weighted shift, the nominal drift, and the correction potential
\begin{equation}\label{eq:theta}
\bar\theta=\sum_k\beta_k\theta_k,\qquad \bar b=b_0+\sigma\bar\theta,\qquad
V_{\bb}=\frac12\Big(\sum_k\beta_k\norm{\theta_k}^2-\norm{\bar\theta}^2\Big).
\end{equation}
Multiplying the exponentials~\eqref{eq:girsanov} and collecting terms gives the identity on which everything else rests (Appendix~\ref{app:algebra}):
\begin{equation}\label{eq:mainfactor}
\boxed{\;\prod_k\ell_k^{\beta_k}=\frac{\dd\Q_{\bar b}}{\dd\R}\,\exp\Big[-\int_0^TV_{\bb}(t,X_t)\,\dd t\Big],\qquad\text{hence}\qquad
\Pp^\star_{\bb}(\dd X)=\frac{g(X_T)}{Z_{\bb}}e^{-\int_0^T(V_{\bb}+U)\dd t}\,\Q_{\bar b}(\dd X)\;}
\end{equation}
where $\Q_{\bar b}$ is the law of the SDE with drift $\bar b$. The composed law is the nominal process reweighted by a known path functional; the weight contains no stochastic integral. For Euler kernels with common covariance the identity holds exactly at finite $\Delta t$ (Appendix~\ref{app:discrete}), so composition adds no discretization error of its own. When a step with a non-linear mean is used instead (a Heun predictor inside the Gaussian kernel, as in Examples~II and~III), we \emph{define} the discrete target as the nominal kernel reweighted by $e^{-V_{\bb}\Delta t}$, a consistent discretization of Eq.~\eqref{eq:mainfactor}. The correction potential splits as
\begin{equation}\label{eq:Vsplit}
V_{\bb}=\frac12\sum_k\beta_k(1-\beta_k)\norm{\theta_k}^2-\sum_{j<k}\beta_j\beta_k\,\theta_j\cdot\theta_k,
\end{equation}
a tempering term for each expert and a pairwise interaction. For consensus, $V_{\bb}=\frac12\sum_k\beta_k\norm{\theta_k-\bar\theta}^2\ge0$ is a disagreement penalty; for fusion of two experts only the interaction survives, $V_{(1,1)}=-\theta_1\cdot\theta_2$, which has either sign. Both terms are independent of the choice of square root $\sigma$, since $\theta_j\cdot\theta_k=(b_j-b_0)^\top a^+(b_k-b_0)$. Running $\Q_{\bar b}$ \emph{without} the weight is a different operation---it is what happens physically when both experts are switched on together (the \emph{deployed} law)---and the two differ by $\exp(\int\theta_1\cdot\theta_2\,\dd t)$.

\begin{remark}[Local exponents]\label{rem:local}
The algebra behind Eq.~\eqref{eq:mainfactor} is pointwise in $(t,x)$, so the exponents may depend on state and time, with $\prod_k\ell_k^{\beta_k}$ replaced by $\exp[\sum_k\int_0^T\beta_k(t,X_t)\,\dd\log\ell_k(t)]$. With $\sum_k\beta_k(t,x)\equiv1$ this is a consensus of locally valid experts: the reference cancels and $V_{\bb}\ge0$ lives where the experts overlap and disagree.
\end{remark}

\subsection{What a drift means: implied objectives}
A drift change is not obviously a ``preference''. The following lemma shows that it is one whenever it is of gradient type, and it computes the preference.
\begin{lemma}[Implied objective]\label{lem:implied}
Write $\cL_bf=b\cdot\nabla f+\frac12a:\nabla^2f$. If $\theta_k=\sigma^\top\nabla\psi_k$ for a smooth $\psi_k(t,x)$, then along paths of $\R$
\begin{equation}\label{eq:implied}
\frac{\dd\Pp_k}{\dd\R}[X]=\exp\Big[\psi_k(T,X_T)-\psi_k(0,x_0)-\int_0^TV_k(t,X_t)\,\dd t\Big],\qquad V_k:=e^{-\psi_k}(\partial_t+\cL_{b_0})e^{\psi_k}.
\end{equation}
Thus $\Pp_k$ is the Doob transform of $\R$ for the terminal preference $g_k=e^{\psi_k(T,\cdot)}$ and the running potential $V_k$, with backward function $h_k=e^{\psi_k}$. If the same drift change is applied on top of a different reference with drift $b_0+\Delta$, the implied potential becomes $V_k+\Delta\cdot\nabla\psi_k$.
\end{lemma}
Every expert with one-dimensional noise is of gradient type, and so is every expert that was obtained as a Doob transform or an optimal controller. Non-gradient drift changes remain legitimate experts for Eq.~\eqref{eq:core}, but they are not Feynman--Kac reweightings of the reference, and the fusion reading of Sec.~\ref{sec:semantics}(a) does not apply to them. The last sentence of the lemma quantifies the price of an expert built on a simpler reference; it is used in Example~I.

\subsection{The composed backward function is an interaction}\label{sec:interaction}
The exact sampler of Eq.~\eqref{eq:mainfactor} is the Doob transform of the nominal process: with $V=V_{\bb}+U$,
\begin{equation}\label{eq:backward}
\big(\partial_t+\cL_{\bar b}-V\big)h=0,\quad h(T,\cdot)=g,\qquad
\dd X_t=\big[\bar b+a\nabla\log h\big]\dd t+\sigma\,\dd W_t,\qquad Z_{\bb}=h(0,x_0).
\end{equation}
That each expert has already been computed does not mean that this $h$ is known. But part of it is.
\begin{proposition}[Interaction factorization]\label{prop:factor}
Let every expert be of gradient type, $\theta_k=\sigma^\top\nabla\log h_k$, with implied $(V_k,g_k)$ as in Lemma~\ref{lem:implied}, and let $H_{\bb}$ solve the \emph{reference} backward problem for the combined reweighting,
$(\partial_t+\cL_{b_0}-\sum_k\beta_kV_k-U)H_{\bb}=0$, $H_{\bb}(T,\cdot)=g\prod_kg_k^{\beta_k}$. Then the solution of Eq.~\eqref{eq:backward} is
\begin{equation}\label{eq:factor}
h=\frac{H_{\bb}}{\prod_kh_k^{\beta_k}},\qquad\text{so that}\qquad \bar b+a\nabla\log h=b_0+a\nabla\log H_{\bb}.
\end{equation}
\end{proposition}
In words: the experts supply the one-body part $\sum_k\beta_k\log h_k$ of the composed log-backward function exactly, and $\log h$ is the connected remainder. Reuse pays when the remainder is easier to represent than the whole. Three cases are exact.
\begin{corollary}[Orthogonal experts]\label{cor:orth}
If $V_{\bb}\equiv0$---in particular for $\beta_k\in\{0,1\}$ and $\theta_j\cdot\theta_k\equiv0$ for $j\ne k$---and $C\equiv1$, then $h\equiv1$: the composed law \emph{is} the nominal process $\Q_{\bar b}$. With a query, $h$ is the backward function of $C$ alone under $\Q_{\bar b}$.
\end{corollary}
\begin{corollary}[Boundary term]\label{cor:boundary}
If $V_{\bb}\,\dd t=-\dd F(t,X_t)$ along paths, with $F$ depending only on noise-free coordinates, then the composed law is the nominal process reweighted by the endpoint factor $e^{F(T,X_T)}$, and $h(t,x)=e^{-F(t,x)}\E^{t,x}_{\Q_{\bar b}}[g(X_T)e^{F(T,X_T)}e^{-\int_t^TU\dd s}]$. A velocity-proportional damping expert combined with a position-dependent force expert in a mechanical system with one degree of freedom is of this type.
\end{corollary}
\begin{corollary}[Disagreement]\label{cor:disagree}
For consensus, $V_{\bb}\ge0$ and $h\le\E^{t,x}_{\Q_{\bar b}}[g(X_T)]$: the interaction can only suppress.
\end{corollary}
Beyond these cases, Jensen's inequality gives a computable approximation,
\begin{equation}\label{eq:cumulant}
\log h(t,x)\ \ge\ \E^{t,x}_{\Q_{\bar b}}\Big[\log g(X_T)-\int_t^TV(s,X_s)\,\dd s\Big],
\end{equation}
whose right-hand side is the first term of a cumulant expansion in the interaction and can be estimated from nominal simulations alone. Its gradient gives a heuristic first correction to the nominal drift (the gradient of a lower bound need not improve a proposal, so we use it only where it can be checked). In the Gaussian example of Sec.~\ref{sec:gauss} it already closes most of the gap (Sec.~\ref{sec:e0}).

\subsection{A solvable example: two Gaussian endpoint experts}\label{sec:gauss}
Let $\R$ be $\dd X=\sqrt\varepsilon\,\dd W$ on $[0,T]$ from $x_0=0$, and let expert $k=1,2$ prefer the endpoint $m_k=a\mp\mu$: $L_k=\exp[-(X_T-m_k)^2/2s_0^2]$. With time-to-go $\tau=T-t$ and $u=s_0^2+\varepsilon\tau$, the cached expert drifts are $b_k=-\varepsilon(x-m_k)/u$. Fusion targets a Gaussian endpoint preference of variance $s_0^2/2$ centered at $a$, and everything is explicit:
\begin{equation}\label{eq:gauss}
\bar b=-\frac{2\varepsilon(x-a)}{s_0^2+\varepsilon\tau},\qquad
b^\star=-\frac{2\varepsilon(x-a)}{s_0^2+2\varepsilon\tau},\qquad
V_{(1,1)}=-\frac{\varepsilon\big[(x-a)^2-\mu^2\big]}{(s_0^2+\varepsilon\tau)^2}.
\end{equation}
Three lessons hold in general. (i) Summing expert drifts \emph{overshoots}: each expert has already accounted for the diffusive spreading of the reference, and the sum counts it twice; the ratio $\bar b/b^\star=(s_0^2+2\varepsilon\tau)/(s_0^2+\varepsilon\tau)$ lies in $[1,2)$. (ii) The correction potential is positive between the targets, where the experts pull apart, and negative outside, where they agree (Fig.~\ref{fig:onestep}b); its Doob gradient is repulsive and undoes the overshoot. (iii) The first-cumulant approximation~\eqref{eq:cumulant} can be evaluated in closed form here and gives the drift $\bar b+\frac{2\varepsilon(x-a)}{3u^4}(u^3-s_0^6)$, which removes two thirds of the overshoot at long times-to-go.

\subsection{Families of compositions}\label{sec:family}
As a function of $\bb$, Eq.~\eqref{eq:core} is an exponential family on path space with sufficient statistics $\log\ell_k$:
\begin{equation}\label{eq:expfam}
\partial_{\beta_k}\log Z_{\bb}=\E_{\Pp^\star_{\bb}}[\log\ell_k],\qquad
\partial_{\beta_j}\partial_{\beta_k}\log Z_{\bb}=\mathrm{Cov}_{\Pp^\star_{\bb}}(\log\ell_j,\log\ell_k).
\end{equation}
Three consequences matter in practice. First, $\log Z_{\bb}$ is convex and the admissible set $\{\bb:Z_{\bb}<\infty\}$ is convex. Second, for $C\equiv1$ H\"older's inequality gives $Z_{\bb}\le1$ on the simplex $\sum_k\beta_k\le1$, so consensus is always well defined, whereas outside the simplex---fusion included---finiteness must be checked; it is automatic for bounded reweightings $0<L_k\le1$ but can fail when an implied objective is unbounded
(as for droop, Eq.~\eqref{eq:droop-implied}, once synchronism is lost and the swing energy decreases without bound). Third, one weighted ensemble at $\bb$ can be reweighted to nearby $\bb'$ with exact weights; to second order the retained effective sample size is $\exp[-(\bb'-\bb)^\top\Sigma(\bb'-\bb)]$ with $\Sigma$ the covariance in Eq.~\eqref{eq:expfam}. When the experts encode costs, $\bb\mapsto(\E_{\Pp^\star_{\bb}}\log\ell_1,\E_{\Pp^\star_{\bb}}\log\ell_2)$ traces an entropy-regularized trade-off between them: a \emph{statistical Pareto front}, the continuous-path analogue of the sampling-decisions viewpoint of~\citep{chertkov2025sampling}.

\section{Sampling the composition}\label{sec:sampling}
Any guess of the backward function gives an unbiased sampler whose exact weight is the residual of the backward equation along its own paths. Competing instantons of the composed action supply the guess, Gaussian tubes dress it, and resampling along time carries it through many noise variables.

\subsection{Guided proposals and their exact weights}
Any smooth positive guess $\widehat h$ of the backward function defines a guided SDE $\dd X=(\bar b+a\nabla\log\widehat h)\dd t+\sigma\dd\widehat W$ with law $\widehat\Q$, and the exact weight of each sample is
\begin{equation}\label{eq:residual}
\frac{\dd\Pp^\star_{\bb}}{\dd\widehat\Q}[X]=\frac{\widehat h(0,x_0)}{Z_{\bb}}\,\frac{g(X_T)}{\widehat h(T,X_T)}\,
\exp\Big[\int_0^T\frac{(\partial_t+\cL_{\bar b}-V)\widehat h}{\widehat h}(t,X_t)\,\dd t\Big]
\end{equation}
(Appendix~\ref{app:proofs}). The weight is the exponentiated relative residual of the backward equation along the sampler's own paths: the variance of the sampler is the failure of $\widehat h$ to solve Eq.~\eqref{eq:backward} where it matters. The choice $\widehat h\equiv1$ is the nominal process; Proposition~\ref{prop:factor} suggests guesses of the form $\widehat h=\widehat H/\prod_kh_k^{\beta_k}$, i.e.\ approximations of the remainder only. In computations it is often simpler to accumulate the Girsanov exponent of $\widehat\Q$ relative to $\Q_{\bar b}$ directly; the two are equal. Related control-based importance samplers are reviewed in~\citep{hartmann2012,nusken2021}.

\subsection{Weak noise: composed actions}\label{sec:weaknoise}
With $\sigma=\sqrt\varepsilon\,\sigma_0$ and $b_k=b_0+u_k$, the logarithm of Eq.~\eqref{eq:core} at order $\varepsilon^{-1}$ is the composed action
\begin{equation}\label{eq:action}
\cS_{\bb}[x]=\frac12\int_0^T\norm{\dot x-\bar b}^{2}_{a_0^{-1}}\dd t
+\frac12\int_0^T\Big[\sum_k\beta_k\norm{u_k}^{2}_{a_0^{-1}}-\Big\lVert\sum_k\beta_ku_k\Big\rVert^{2}_{a_0^{-1}}\Big]\dd t,\qquad \bar b=b_0+\sum_k\beta_ku_k .
\end{equation}
Three remarks make it usable. \emph{Scaling:} expert drifts $u_k=O(1)$ arise from reweightings of strength $\varepsilon^{-1}$ (rare-event experts) and change the instantons; experts from $O(1)$ reweightings have $u_k=O(\varepsilon)$ and change only prefactors. The $O(\varepsilon)$ part of a cached drift enters at the order of the fluctuation determinant, so prefactor calculations must not treat $u_k$ as $\varepsilon$-independent. \emph{Telescoping:} for gradient experts, $u_k=-a_0\nabla\Phi_k$ with $\Phi_k=-\varepsilon\log h_k$,
\begin{equation}\label{eq:telescope}
\cS_{\bb}[x]=\cS_0[x]+\sum_k\beta_k\big(A_k[x]-\Phi_k(0,x_0)\big),\qquad A_k[x]=\Phi_k(T,x_T)+\varepsilon\int_0^TV_k(t,x_t)\,\dd t,
\end{equation}
which is the weak-noise face of Proposition~\ref{prop:factor}: composed instantons are the instantons of the summed implied costs, expert instantons are natural initial guesses, and continuation in $\bb$ from one expert to the composed problem is a natural homotopy. \emph{Kinks:} each $\Phi_k$ is only piecewise smooth in weak noise, with kinks where expert $k$'s own instantons exchange dominance. The cached drifts are steep there; a minimizer of Eq.~\eqref{eq:action} written in terms of $\bar b$ must not assume smooth fields.

\subsection{Competing instantons and dressing}\label{sec:dressing}
Under a rare-event constraint one seeks the local minimizers $x^\star_\ell$ of the composed action, their actions $S_\ell$, and where feasible their fluctuation prefactors. In the experiments we report the minimum of the discrete action as $J$, the noise cost plus the integrated interaction minus the logarithm of the event factor. The union of these minimizers is multimodal; no single trajectory has to ``split''. A practical sampler (i) builds, around each relevant instanton, a local guess $\widehat h_\ell$---a Gaussian tube whose center follows the instanton and whose gradient on the instanton reproduces its velocity---and (ii) combines them by the \emph{or} rule~\eqref{eq:or}, $\widehat h=\sum_\ell\widehat h_\ell$ with relative normalizations $e^{-S_\ell^{\rm rem}(t)}$ given by the action remaining along each instanton. The exact weight~\eqref{eq:residual} makes the estimator unbiased whatever the quality of the tubes. If instead a route is drawn first and one component is run, the weight must still use the full mixture density, $\Psi/\sum_\ell w_\ell(\dd\widehat\Q_\ell/\dd\R)$ with $\Psi=C\prod_k\ell_k^{\beta_k}$; using only the drawn component's density is the classic error. A guide built on one instanton alone can show a respectable effective sample size while missing an entire route, and nothing in its own weights reveals the missing route. Section~\ref{sec:eflow} shows an example. Feedback guides built from (sub)solutions of the Hamilton--Jacobi equation are asymptotically efficient even with several routes~\citep{dupuis2007,vandeneijnden2012}; our tubes are a crude, local version of such guides.

\subsection{Gaussian dressing at finite noise, branching instantons, and adaptive refinement}\label{sec:finite-dressing}
\paragraph{Discrete-time Gaussian tubes.} Matrix Riccati equations for the fluctuation prefactors around instantons are standard~\citep{schorlepp2021,bouchet2022,grafke2024}; we use a discrete-time form: because all weights are exact for the time-discretized process, it is natural to dress the instanton of the \emph{discrete} problem.
 Let the step kernel be $x_{n+1}\sim\mathcal N(F_n(x_n),\Sigma_n)$ with $F_n(x)=x+\bar b(t_n,x)\Delta t$ and $\Sigma_n=a(x)\Delta t$, possibly singular, and let $x^\star_{0:N}$ be an instanton, i.e.\ a minimizer of the discrete action $\frac12\sum_n|\xi_n|^2+\sum_nV(x_n)\Delta t-\log g(x_N)$ over the noise sequence $\xi$. We approximate the log-backward function near the instanton by a quadratic,
\begin{equation}\label{eq:tube}
\log\widehat h_n(x)=c_n+p_n\cdot(x-x^\star_n)-\tfrac12(x-x^\star_n)^\top A_n(x-x^\star_n),
\end{equation}
and propagate it backward exactly through the Gaussian step and to second order through $F_n$. With $G=(I+A_{n+1}\Sigma_n)^{-1}$, $p'=Gp_{n+1}$, $A'=GA_{n+1}$, $m_0=F_n(x^\star_n)-x^\star_{n+1}$ and $q=p'-A'm_0$,
\begin{align}
c_n&=c_{n+1}+\tfrac12p_{n+1}^\top G^\top\Sigma_n p_{n+1}-\tfrac12\log\det(I+\Sigma_nA_{n+1})+p'\cdot m_0-\tfrac12m_0^\top A'm_0-V(x^\star_n)\Delta t,\nonumber\\
p_n&=J_n^\top q-\nabla V\,\Delta t,\qquad
A_n=J_n^\top A'J_n-\textstyle\sum_kq_k\nabla^2F_{n,k}+\nabla^2V\,\Delta t,\label{eq:riccati}
\end{align}
with $J_n=\nabla F_n(x^\star_n)$ and terminal data $c_N=\log g$, $p_N=\nabla\log g$, $A_N=-\nabla^2\log g$ at $x^\star_N$. On the instanton $\sigma^\top p_{n+1}\sqrt{\Delta t}$ reproduces its noise $\xi_n$, the recursion is a discrete Riccati equation (the continuous-time limit is the familiar matrix Riccati equation of linear--quadratic control), no inverse of $\Sigma$ is needed, and stiff fast modes---such as network bus angles in Example~III---are treated exactly. The recursion is valid only while $\det(I+\Sigma_nA_{n+1})>0$ along the instanton, which has to be monitored. Two outputs follow. The \emph{Laplace estimate} of the route's contribution is $Z_\ell\approx e^{c_0}$, so that $Z\approx\sum_\ell e^{c_{0,\ell}}$ over competing instantons; it includes the fluctuation determinant and is exact for linear--Gaussian problems. The \emph{tube guide} is the discrete-optimal mean shift of each step under the \emph{or} mixture $\widehat h=\sum_\ell\widehat h_\ell$ of Eq.~\eqref{eq:tube}. For threshold events (a trip level, an exceedance) the terminal curvature along the event's normal is replaced by zero, i.e.\ by exponential tilting~\citep{glasserman1997}, since the event is a half-space and not a target point. Gaussian tubes around instantons have been used as importance-sampling proposals for stochastic partial differential equations~\citep{ebener2019}.

\paragraph{Branching instantons and decision times.} Competing instantons for the same or for alternative targets often share an initial segment and separate at a \emph{decision time}: a Y in path space. The trunk is the common, cheapest way to leave the initial state (in Example~III a surge at the data-center bus; in Example~II the approach to the front stagnation point), and the branches are route-specific (which transformer overloads; over or under the cylinder, into which vortex). Unlike the sibling Y of Appendix~\ref{sec:floor}, whose branch point is chosen by the sampler, this Y is a property of the composed problem, and its decision time tells a sampler how late it may commit to a route. With an \emph{or} guide the commitment is made automatically by the mixture responsibilities. A related diagnostic---how late a guided sampler may begin to steer---is derived in Appendix~\ref{app:floor}.

\paragraph{When Gaussian dressing is not enough.} At finite noise the quadratic~\eqref{eq:tube} can be wrong away from the instanton---near separatrices, saddles and hyperbolic points, inside strongly sheared regions, and for events produced by many moderate fluctuations rather than one large one. The weight~\eqref{eq:residual} still makes the estimator unbiased, but its variance may then exceed that of the nominal process. A simple remedy that keeps the Gaussian form is \emph{adaptive} dressing: an affine feedback $v_n(x)=k_n+K_n(x-\mu_n)$ is refitted from the weighted samples of the previous round by least squares of the realized noise on $(1,x)$---the cross-entropy method for diffusions~\citep{rubinstein2004,zhang2014}---starting from the nominal process or from the instanton tubes. Instantons then supply the routes and the initial guide, and the adaptive step supplies the finite-noise correction.

\paragraph{Instantons as twisting functions.} The same tubes can steer a population instead of one path at a time. In guided and twisted Feynman--Kac sequential Monte Carlo (SMC)~\citep{delmoral2004,whiteley2014,guarniero2017,heng2020}, particles are advanced with the tube mean shift as the proposal. At each step a particle's log-weight gains its exact Girsanov and potential terms plus the increment $\psi_{n+1}(x_{n+1})-\psi_n(x_n)$ of the twisting function $\psi_n=\log\widehat h_n$, the logarithm of the tube mixture. The population is resampled whenever its effective sample size falls below half, and the final factor $g/\widehat h_N$ restores the target, so the estimate of $Z$ stays unbiased. Resampling along time stops the weight degeneracy that accumulates over many noise variables; it cannot add what the twisting function never proposes. The flow and the grid show both sides (Secs.~\ref{sec:eflow} and~\ref{sec:egrid}).

\section{Three demonstrations: models and predictions}\label{sec:demos}
The three examples form a ladder in how much of the composed problem the reused experts leave unsolved, and we present them from the bottom rung up. In the molecule (Example~I) the experts act on orthogonal noise and the only price of reuse is an explicit weight for the reference they were built on (Lemma~\ref{lem:implied}, Corollary~\ref{cor:orth}). In the flow (Example~II) the two views are pooled by consensus. The reused experts leave a non-negative disagreement penalty (Corollary~\ref{cor:disagree}) that reroutes rare captures, and the instanton picture with Gaussian dressing prices them. In the grid (Example~III) the two corrections are fused. The reused experts leave an interaction that makes the composed event far rarer than under either correction. This interaction also leaves little room for the composed law itself ($Z_{(1,1)}[1]\approx8\times10^{-4}$). The dressed instantons still price the trip, within a factor of $2.5$ at the baseline noise and more closely as the noise is reduced. One-shot importance sampling degenerates in the $6000$ noise variables. Sampling the trip therefore requires the instantons as twisting functions of an SMC sampler. Proposition~\ref{prop:factor} applies to the molecule and the grid, whose experts are of gradient type, but not to the camera drifts of the flow.

The demonstrations are deliberately small: the flow and the molecule have two-dimensional states, so that a grid solution of the relevant backward equation can serve as an oracle; the grid example has a seventeen-dimensional state and is checked against large brute-force ensembles instead. Each is chosen to make one structural case of Sec.~\ref{sec:compose} appear naturally (Table~\ref{tab:geometry}); none is meant as a state-of-the-art model of its field.

\begin{table}[t]\centering\small
\begin{tabularx}{\linewidth}{@{}>{\raggedright\arraybackslash}p{.17\linewidth}>{\raggedright\arraybackslash}X>{\raggedright\arraybackslash}X>{\raggedright\arraybackslash}X@{}}\toprule
 & \textbf{I. Molecule}& \textbf{II. Flow} & \textbf{III. Grid} \\\midrule
What is composed & two subsystems, one complex& two views, one flow & two objectives, one network \\
Operation & fusion of orthogonal experts + query& local consensus, $\chi_A+\chi_B=1$ & fusion, $\bb=(1,1)$ \\
Correction & $V=0$ (Cor.~\ref{cor:orth}); mismatch weight (Lemma~\ref{lem:implied})& $V=\frac12\chi_A\chi_B(U_A-U_B)^\top a^{-1}(U_A-U_B)\ge0$ (Cor.~\ref{cor:disagree}) & $V=-\theta_1\cdot\theta_2$ at the shared generator (not a boundary term) \\
Noise, dynamics & additive, reversible& multiplicative, anisotropic near the wall; slip wall & degenerate, inertial, stiff network; 17 state variables \\
Rarity & joint event, $Z=2$--$8\times10^{-4}$& significant noise; capture probability $10^{-2}$--$10^{-3}$ & trip $7$--$140\times$ rarer than under either correction; experts nearly incompatible ($Z[1]\approx8\times10^{-4}$)
 \\
Competing routes & receptor first vs.\ ligand first& over vs.\ under the cylinder, same-side vs.\ cross routes (double Y) & G2 vs.\ G3 transformer; shared surge trunk (Y) \\
Left after reuse & one explicit weight& a penalty that reroutes captures & an interaction that suppresses the event \\
Role in the paper & reuse with a mismatched reference is exact& the composition reroutes captures; dressed instantons price it & the composition suppresses the event; dressed instantons price it within $2.5\times$ and twist an {SMC} sampler for it
 \\
Scale-up & dcTMD- and Markov-state-model-derived models& measured particle-tracking data, simulated wakes & IEEE 39-bus, WECC \\
\bottomrule\end{tabularx}
\caption{\textbf{Three composition geometries.} The row ``Left after reuse'' is the ladder of Sec.~\ref{sec:demos}, from one explicit weight (molecule) to an interaction that suppresses the event (grid).}\label{tab:geometry}
\end{table}

\subsection{Example I: a ligand leaving a receptor that changes shape}\label{sec:mol}
\paragraph{Physics.} Wolf, Lickert, Bray and Stock reduced ligand unbinding to a Langevin equation along the ligand--protein separation $s$, with free-energy and friction profiles $G(s)$ and $\Gamma(s)$ extracted from dissipation-corrected targeted molecular dynamics (dcTMD)~\citep{wolf2018,wolf2020}; follow-up work identified distinct unbinding routes~\citep{wolf2023}. Escape over a barrier in such a Langevin model is the classical Kramers problem~\citep{kramers1940,hanggi1990}. Proteins also change shape, and ligand binding and conformational change are coupled: the ligand may bind first and induce the change~\citep{koshland1958}, or the protein may change first and be selected by the ligand~\citep{monod1965,hammes2009,greives2014,vogt2012}; trypsin, the receptor in~\citep{wolf2020}, has several slowly interconverting binding-competent conformations~\citep{plattner2015}. For trypsin with benzamidine, rare-event simulations reproduce the measured unbinding rate~\citep{tiwary2015,teo2016}.

\paragraph{Model.} We add a receptor coordinate $q$ (active near $q=+1$, inactive near $q=-1$) and work in the overdamped limit with $k_BT=1$:
\begin{equation}\label{eq:mol}
\dd s=-D_s\,\partial_s\Phi\,\dd t+\sqrt{2D_s}\,\dd W^s,\qquad \dd q=-D_q\,\partial_q\Phi\,\dd t+\sqrt{2D_q}\,\dd W^q,\qquad \Phi=G(s)+U_q(q)+W(s,q),
\end{equation}
with $U_q(q)=u_0(q^2-1)^2+\frac12\Delta q$ (the apo receptor prefers the inactive shape) and the coupling $W(s,q)=-\mu B(s)\frac{1+q}{2}+\lambda B_\ddagger(s)\frac{1-q}{2}$, where $B$ and $B_\ddagger$ are smooth indicators of the bound well and of the exit barrier: a bound ligand stabilizes the active shape by $\mu$, and the inactive shape partly closes the exit, raising the exit barrier by $\lambda$ (the \emph{occlusion}). For the first stage we replace the tabulated $G$ by a parametric well--barrier--plateau profile; $q$ and $W$ are modeling assumptions of this demonstration, not published data.

\paragraph{Experts.} The \emph{ligand expert} is the Doob drift $u_1(t,s)$ that steers $s$ out of the pocket by time $T$ in the ligand-only model ($\Phi=G$); the \emph{receptor expert} is the Doob drift $u_2(t,q)$ that steers $q$ to the inactive shape in the receptor-only model ($\Phi=U_q$). Each is cheap (a one-dimensional backward equation); neither knows about the other or about $W$. They act on independent noise directions, so their product is the nominal process with no correction potential (Corollary~\ref{cor:orth}). The target, however, is the event ``ligand gone and receptor inactive at $T$'' under the \emph{coupled} reference, $\Pp^{\rm target}\propto g_1(s_T)g_2(q_T)\,\R$, and the experts were built on the wrong reference. Lemma~\ref{lem:implied} prices this exactly by a \emph{mismatch weight}:
\begin{equation}\label{eq:mol-residual}
\frac{\dd\Pp^{\rm target}}{\dd\Q_{b_0+u_1+u_2}}[X]=\frac{h_1(0,s_0)h_2(0,q_0)}{Z}\exp\Big[-\frac{1}{2k_BT}\int_0^T\big(u_1\,\partial_sW+u_2\,\partial_qW\big)(t,X_t)\,\dd t\Big].
\end{equation}
Here $x=(s,q)$; $u_1$ is the $s$-component of the added drift and $u_2$ its $q$-component, and $\Q_{b_0+u_1+u_2}$ is the coupled reference with both expert drifts added.
The remaining backward function $h=H/(h_1h_2)$ of Proposition~\ref{prop:factor} carries the cooperativity that neither expert has: which comes first.

\paragraph{Predictions.} With weak occlusion the receptor tends to switch first (its own switching barrier is small); as $\lambda$ grows the ligand should leave first. Running the experts without the mismatch weight should miss this dependence entirely, since the experts were built without $\lambda$.

\subsection{Example II: a tracer behind a cylinder, seen by two cameras}\label{sec:flow}

\paragraph{Physics.} A passive tracer in a prescribed incompressible velocity field $U(x)$ with velocity fluctuations obeys the It\^o SDE
\begin{equation}\label{eq:tracer}
\dd X_t=U(X_t)\,\dd t+\sigma(X_t)\,\dd W_t .
\end{equation}
For $U$ we take the classical F\"oppl model of the steady wake behind a circular cylinder at low Reynolds number~\citep{foppl1913,saffman1992,tang1997,protas2004}: uniform flow past a cylinder of radius $R$ plus a pair of counter-rotating point vortices in equilibrium with the stream, with their images inside the cylinder (complex velocity $\overline{U}=U_\infty(1-R^2/z^2)-\frac{i\Gamma}{2\pi}\big[\frac1{z-z_v}-\frac1{z-R^2/\bar z_v}\big]+\text{mirror}$). In units $R=U_\infty=1$ we use the equilibrium at $z_v=1.8\pm0.709i$ ($|\Gamma|=8.27$) and smooth the vortex cores over a radius $0.6$. The resulting field has the features of a real near wake~\citep{coutanceau1977} (Fig.~\ref{fig:flow}a): a front stagnation point, two separation points on the rear half ($49.5^\circ$ from the rear axis), two attached vortices, and a closure point on the axis at $x=2.83$. Two simplifications are deliberate. The boundary layer is not resolved: the wall is a slip wall, at which tracers are reflected, and separation is imposed by the vortices rather than produced by viscosity. And the flow is steady and symmetric, as below the onset of vortex shedding~\citep{williamson1996}; a shedding wake is the natural next step~\citep{jung1993,duan1997}. Velocity fluctuations scale with the local flow speed, with a floor, and their wall-normal part is blocked by the impermeable wall:
\begin{equation}\label{eq:sigma-flow}
\sigma(x)=s\,\big(\sigma_{\rm f}+\alpha|U(x)|\big)\big[f(r)\,\hat n\hat n^\top+\hat t\hat t^\top\big],\qquad f(r)=\Big[\frac{(r-1)^2+\epsilon^2}{(r-1)^2+\ell^2}\Big]^{1/2},
\end{equation}
with $\hat n,\hat t$ the radial and azimuthal unit vectors, $\sigma_{\rm f}=0.08$, $\alpha=0.22$, $\ell=0.15$, $\epsilon=0.01$, and an overall noise level $s$ (not the ligand separation $s$ of Example~I). Away from the wall ($r-1\gg\ell$) this is isotropic Wiener noise whose amplitude is proportional to the local speed, plus a floor; the floor keeps the path laws mutually absolutely continuous at stagnation points, and the factor $f(r)$ only blocks wall-normal fluctuations within about $0.15R$ of the impermeable wall. The noise is weakest where the flow is slowest---at the stagnation and separation points and in the vortex cores---which is where the rare event is decided. Large-deviation theory also describes the tails of tracer dispersion in steady cellular flows~\citep{haynes2014}. Experts that differ only in the mean drift share this noise model, as Eq.~\eqref{eq:core} requires.

\paragraph{Experts.} Camera $A$ watches the neighborhood of the upper separation point, camera $B$ the upper vortex (and, for symmetry, their mirror images below the axis). Each yields a velocity field, $U_A=U-\frac12\Delta U$ and $U_B=U+\frac12\Delta U$, and the two disagree in their overlap, the upper shear layer: $\Delta U=b\,\varphi(x)\,\hat e_y$, a cross-stream calibration difference~\citep{sciacchitano2019} with a Gaussian profile $\varphi$ of width $0.3$ centered between the cameras. Both describe the same physics, so the right operation is consensus with \emph{local} exponents, a soft nearest-camera partition $\chi_A(x)+\chi_B(x)=1$ (Remark~\ref{rem:local}), and Eq.~\eqref{eq:Vsplit} gives
\begin{equation}\label{eq:views}
\bar b=\chi_AU_A+\chi_BU_B,\qquad V=\tfrac12\,\chi_A\chi_B\,\Delta U^\top a(x)^{-1}\Delta U\ \ge0 .
\end{equation}
The penalty lives where the views overlap and disagree, and it is largest where the noise is weak: a fixed calibration difference matters more in quiet regions of the flow. Pooling is a modeling choice with a definite meaning: the pooled law is the law closest on average, in relative entropy, to the two camera laws, each trusted only in its own part of the flow (Sec.~\ref{sec:semantics}), and it penalizes histories that pass where the cameras disagree. That is a statement about the pooled model, not about the flow; simply averaging the two drifts, $\Q_{\bar b}$ without the penalty, is a different law, and we report both. The query is capture in either vortex at time $T$: $g=g_{\rm up}+g_{\rm lo}$, Gaussian windows of radius $r_t=0.18$ at the two vortex centers, an \emph{or} of two targets.

\paragraph{Predictions.} A tracer released on the center line upstream meets the front stagnation point and must decide to pass over or under the cylinder; to enter a vortex it must then cross a separation streamline. We therefore expect four instantons: over or under the cylinder, then into the vortex on the tracer's side or into the one on the other side. We expect them to form a double Y\@. Its trunk leads to the front stagnation point, and its first branching is over/under. Its second branching is between entry into the vortex on the same side and continuation around that vortex, across the axis, into the vortex on the other side. We call these the \emph{same-side} and the \emph{cross} routes. A disagreement in the upper shear layer should penalize the routes through it and shift captures to the lower vortex. Because the noise is not weak, fluctuation prefactors should matter as much as actions.

\paragraph{Variant: from one tracer to many.} For two tracers in one prescribed flow with independent molecular noise, two single-tracer experts act on orthogonal noise directions, so their product is exact with no correction potential (Corollary~\ref{cor:orth}) and every genuinely two-particle question (encounter, joint capture) sits in the query alone. This is the cleanest entry point to multi-particle sampling from a single-particle generative model such as~\citep{li2024}. It ceases to be a Girsanov problem for tracers in a random flow averaged over realizations, because they then share noise and the pair law has a different diffusion matrix from the independent product; that case needs the finite-step kernels of Appendix~\ref{app:discrete} and cloud-level diagnostics~\citep{chertkov2026ellipsoid,ettel2026}, and is left for separate work.

\subsection{Example III: a power grid after an AI-training burst}\label{sec:grid}

\paragraph{Physics.} A synchronous generator is a heavy rotating mass whose rotor angle $\delta_i$ advances at the grid frequency; $\omega_i=\dot\delta_i$ is its frequency deviation. Newton's law for rotation (the swing equation~\citep{kundur1994,machowski2008}) balances mechanical input against the electrical power the generator delivers into the network. We use the WSCC nine-bus system~\citep{anderson2003,sauer1998}. Three classical machines behind their transient and step-up (GSU) transformer reactances feed buses 4, 7, 9. Six lossless lines connect them to the load buses 5, 6, 8. Frequency-dependent loads give the network bus angles $\varphi_j$ first-order dynamics (the structure-preserving model of~\citep{bergen1981}, analyzed as coupled oscillators in~\citep{dorfler2012}):
\begin{equation}\label{eq:grid9}
\begin{aligned}
\dd\delta_i&=\omega_i\,\dd t,\quad
M_i\,\dd\omega_i=\big[P^m_i-(k_i+D_i)\,\omega_i-F_i+u_i\big]\dd t+\sigma_g\,\dd W_i,\quad F_i=E\,b_i\sin(\delta_i-\varphi_{\mathrm{bus}(i)}),\\
D^L_j\,\dd\varphi_j&=\Big[\textstyle\sum_iF_i\mathbf 1_{\mathrm{bus}(i)=j}-P^L_j(t)-y_j-\sum_kB_{jk}\sin(\varphi_j-\varphi_k)\Big]\dd t,\qquad
\dd y_j=-\frac{y_j}{\tau_c}\,\dd t+\sigma_j\,\dd W^L_j .
\end{aligned}
\end{equation}
Here $F_i$ is the power through the GSU transformer of generator $i$, which feeds bus $\mathrm{bus}(i)$ through the susceptance $b_i$ of its transient and GSU reactances, $B_{jk}$ are the line susceptances, and $k_i$ is the preset governor droop (5\% on machine base). Noise acts on the mechanical power of every generator. The three loads fluctuate as Ornstein--Uhlenbeck processes $y_j$ with correlation time $\tau_c=0.25$\,s, most strongly at the data-center bus~8 (stationary standard deviation $39$\,MW against $5$\,MW at buses 5 and 6). At $t=0$ the draw of the data center jumps by $150$\,MW (the burst: a synchronized AI-training phase) and its draw keeps fluctuating. The GSU transformers of generators 2 and 3 (G2, G3) each carry a short-time overload relay~\citep{ieee2012} with a heat state $\dot H_i=\tau^{-1}[(F_i/F_i^{\rm rate})^2-1]_+$ (smoothed), which trips the transformer when $H_i\ge1$. Transient swings, not only static flows, can overload lines and start cascades~\citep{schafer2018cascades}. The state has seventeen components (three rotor angles, three frequencies, six bus angles, two heat states, three load fluctuations), the noise has six, and the bus-angle dynamics is stiff ($D^L_j/B\approx3$\,ms). (Notation: bus angles are written $\varphi_j$ to keep $\theta_k$ for drift shifts.)

\paragraph{Experts.} The reference $\R$ is Eq.~\eqref{eq:grid9} with $u=0$: preset droop only. Expert~1 is a \emph{droop retune} at the generator electrically closest to the data center (G2), $u_1=-\Delta k\,\omega_2$: it makes G2 pick up more of a frequency dip. Expert~2 is a \emph{GSU limiter} at G2 and G3, $u_{2,i}=-k_F\,\partial_{\delta_i}C_F$, the gradient of a soft wall $C_F=\sum_{i=2,3}w\,\mathrm{softplus}[(F_i-0.95F_i^{\rm rate})/w]$. Both act on the mechanical-power channels, so they are legitimate drift changes in the range of $\sigma$ (Appendix~\ref{app:algebra}). The droop retune is of gradient type, and Lemma~\ref{lem:implied} gives its implied objective. The limiter is also of gradient type:
 it acts on the mechanical-power channels through the gradient of $C_F$, so $\theta_2=\sigma^\top\nabla\psi_2$ with $\psi_2=-\sum_{i=2,3}(M_ik_F/\sigma_g^2)\,\omega_i\,\partial_{\delta_i}C_F$. By Lemma~\ref{lem:implied} and Proposition~\ref{prop:factor} the fused law is therefore the Doob transform of the reference for the sum of the two implied objectives: the law of the grid under the single controller that is optimal, in the sense of Eq.~\eqref{eq:gibbs}, for both preferences at once. It answers ``what if the two corrections had been designed together''; running both corrections as deployed, $\Q_{\bar b}$, is a different law.

\paragraph{Implied objective of droop.} The objective is explicit for one generator against a stiff network, $\dd\delta=\omega\,\dd t$, $M\dd\omega=[P-D\omega-K\sin\delta+u]\dd t+\sigma_P\dd W$, with droop $u_1=-k_\omega\omega$ and swing energy $\mathcal E(\delta,\omega)=\frac12M\omega^2-P\delta-K\cos\delta$ (Appendix~\ref{app:proofs}):
\begin{equation}\label{eq:droop-implied}
\log\frac{\dd\Pp_1}{\dd\R}[X]=-\frac{k_\omega}{\sigma_P^2}\Big[\mathcal E(X_T)-\mathcal E(x_0)+\big(D+\tfrac12k_\omega\big)\int_0^T\omega_t^2\,\dd t\Big]+\frac{k_\omega T}{2M}:
\end{equation}
droop is \emph{exactly} an exponential preference for a small terminal energy and a small integrated squared frequency deviation. For the retune $u_1$ in the network~\eqref{eq:grid9} the lemma gives the analogous preference for a small terminal kinetic energy of G2 and a small $\int\omega_2^2\dd t$. The lemma also gives a running term $\propto\omega_2(P^m_2-F_2)$. This term is no longer a total derivative, because $F_2$ depends on the network angles.

\paragraph{Predictions.} For fusion only the interaction survives, and it lives on the shared channel:
\begin{equation}\label{eq:grid9-V}
V_{(1,1)}=-\theta_1\cdot\theta_2=-\kappa\,\omega_2\,\partial_{\delta_2}C_F,\qquad \kappa=\frac{\Delta k\,k_F}{\sigma_g^2},\qquad\text{i.e.}\quad V\,\dd t=-\kappa\,\dd C_F^{(2)}+\kappa\,\partial_{\varphi_7}C_F^{(2)}\,\dd\varphi_7 .
\end{equation}
Here $C_F^{(2)}$ is the $i=2$ term of $C_F$. For two generators and a line between them this would be a pure boundary term (Corollary~\ref{cor:boundary}); in a network the GSU flow depends on a bus angle that moves on its own, and this second term makes the composition genuinely non-trivial. The sign has a physical meaning. During a frequency dip ($\omega_2<0$) with G2's transformer near its rating, the droop retune pushes G2's output up while the limiter pushes it down. Then $V>0$, and fusion suppresses exactly the histories in which the two corrections fight.
 We therefore expect a G2 or G3 trip to be much rarer under the composition than under the reference or under either correction alone, even though the droop retune by itself makes G2 trips \emph{more} likely. The query is an \emph{or} of two events, $g=g_{\rm G2}+g_{\rm G3}$, each a soft indicator of $H_i(T)\ge1$, and its instantons are expected to share a trunk---a surge of the data-center load---and to branch according to which transformer overloads.

\section{Numerical experiments}\label{sec:experiments}
\subsection{Protocol}\label{sec:protocol}
Every experiment has an independent reference answer: closed forms (E0), large brute-force ensembles (E3), or Crank--Nicolson solutions of the relevant backward equation on a grid (E0, E1, E2), which we call the \emph{oracle}. SDEs are integrated by Euler--Maruyama; all likelihood ratios are computed as exact ratios of Euler transition kernels on the realized increments, so that every sampler is exactly unbiased for its time-discretized target and discrete identities hold to round-off. For each proposal we report $\CV^2$, $\ESS/N$, the estimate $\widehat Z$ against the oracle, and, where relevant, route shares. Parameters and numerical details are listed in Appendix~\ref{app:numerics}. The experiments are small by design: the main runs use up to $4\times10^5$ trajectories per estimator; the sampler comparisons of E2 and E3 were repeated with five independent seeds (Appendix~\ref{app:replications}). CPU-normalized comparisons, including the cost of instanton optimization and guide construction, are part of the next stage.

\subsection{E0: the Gaussian pair}\label{sec:e0}
\begin{figure}[t]\centering
\includegraphics[width=\linewidth]{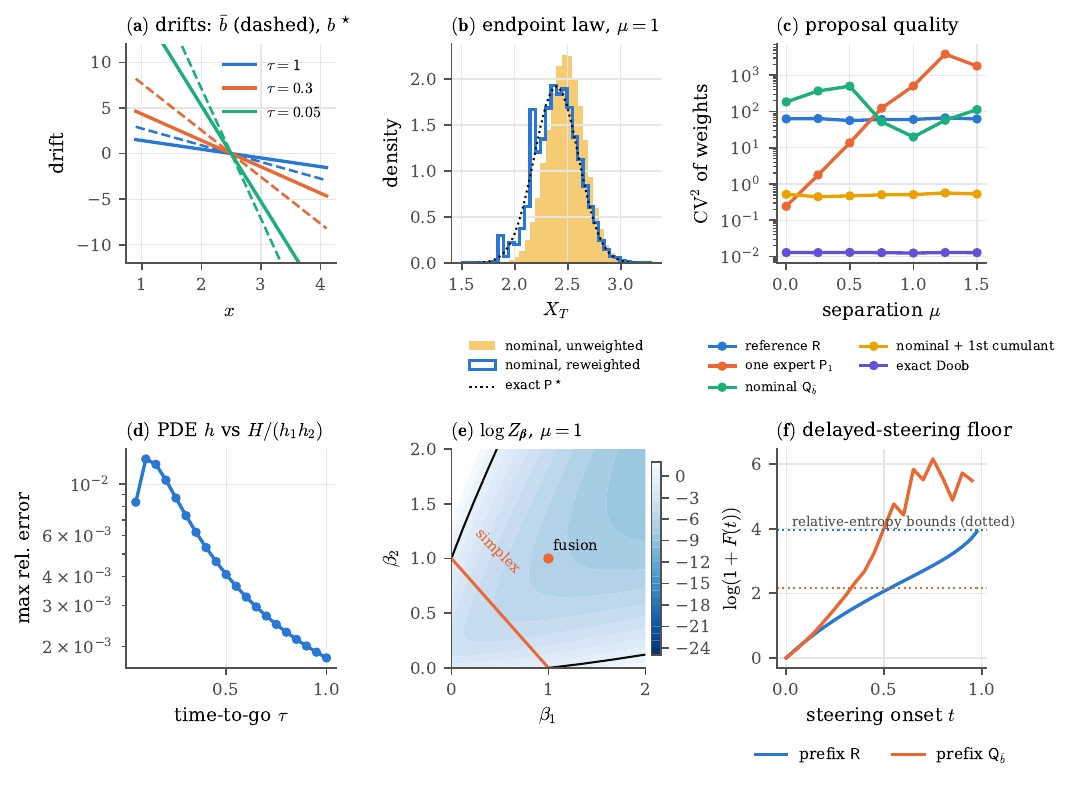}
\caption{\textbf{E0, Gaussian pair: summed drifts overshoot, and approximating only the remainder repairs the proposal.} (a) Nominal drift $\bar b$ (dashed) overshoots the exact Doob drift $b^\star$ (solid) at every time-to-go. (b) Endpoint law of the nominal process, unweighted and reweighted, against the target. (c) $\CV^2$ of five proposals versus the separation $\mu$ of the experts. (d) Relative difference between the direct solution of the composed backward equation and $H/(h_1h_2)$. (e) $\log Z_{\bb}$ over the $\bb$ plane at $\mu=1$, with the simplex and fusion marked. (f) $\chi^2$ floor of delayed steering from the reference and from the nominal prefix, with the corresponding relative-entropy bounds (dotted).}
\label{fig:e0}
\end{figure}

We take $\varepsilon=T=1$, $s_0=0.3$, $a=2.5$, and experts at $a\mp\mu$; the fused target ($\approx2.4$ standard deviations of the reference endpoint) is rare under the reference, and increasing $\mu$ makes the two experts increasingly incompatible ($Z$ falls from $39$ at $\mu=0$ to $4\times10^{-9}$ at $\mu=1.5$). Fig.~\ref{fig:e0} summarizes the results.
\begin{itemize}
\item \emph{Discrete exactness.} Along nominal paths, $\sum_k\log\ell_k$ and $\log(\dd\Q_{\bar b}/\dd\R)-\sum\!V\Delta t$, both computed from Euler kernels, agree to $2\times10^{-14}$.

\item \emph{Interaction factorization.} A direct Crank--Nicolson solution of the composed backward equation~\eqref{eq:backward} agrees with $H/(h_1h_2)$ to $0.18\%$ at $\tau=T$ (at most $1.3\%$ near $\tau\to0$, where the drifts are steepest), and gives $Z=1.4584\times10^{-3}$ against the exact $1.4611\times10^{-3}$ (panel d).

\item \emph{Overshoot.} The nominal process ends at mean $2.483$ and variance $0.030$, against $2.392$ and $0.043$ for the target (panel b); reweighting restores the target but retains only $0.3\%$ of the samples.

\item \emph{Proposal quality} (panel c). The reference has $\CV^2\approx60$ at every $\mu$; a single expert degrades from $0.24$ to $>10^3$ as the experts separate. The uncorrected nominal process is \emph{worse} than the reference: its sample $\CV^2$ ranges from 20 to 500 across runs, the signature of a heavy-tailed weight, and a $4\times10^5$-sample estimate at $\mu=1$ gives $\CV^2\approx2\times10^2$. Adding the gradient of the first-cumulant approximation~\eqref{eq:cumulant}---the cheapest approximation of the remainder---gives $\CV^2=0.44$--$0.57$ at every $\mu$, a hundredfold gain over the reference, with no bias. Exact Doob guidance gives $\CV^2=0.013$, the residual Euler error.

\item \emph{The family} (panel e). $\log Z_{\bb}$ is convex and non-positive on the simplex, as guaranteed by H\"older's inequality; at $\mu=1$ fusion has $\log Z=-6.53$ (matching the closed form to $10^{-14}$) and equal-weight consensus $-5.10$. Two experts that pull toward different endpoints are strongly incompatible.

\item \emph{Delayed steering} (panel f). Guidance applied from the start would need $3.96$ nats of control relative to the reference but only $2.17$ nats relative to the nominal process: composing the experts performs about half of the required steering. Yet the $\chi^2$ floor of the nominal prefix ends higher ($\log(1+F)\approx5.5$ against $3.9$): the nominal process is closer to the target in relative entropy but farther in the second moment that controls importance sampling. Both floors respect the bound~\eqref{eq:energy}.
\end{itemize}

\subsection{E1: a ligand expert and a receptor expert}\label{sec:emol}

\begin{figure}[t]\centering
\includegraphics[width=\linewidth]{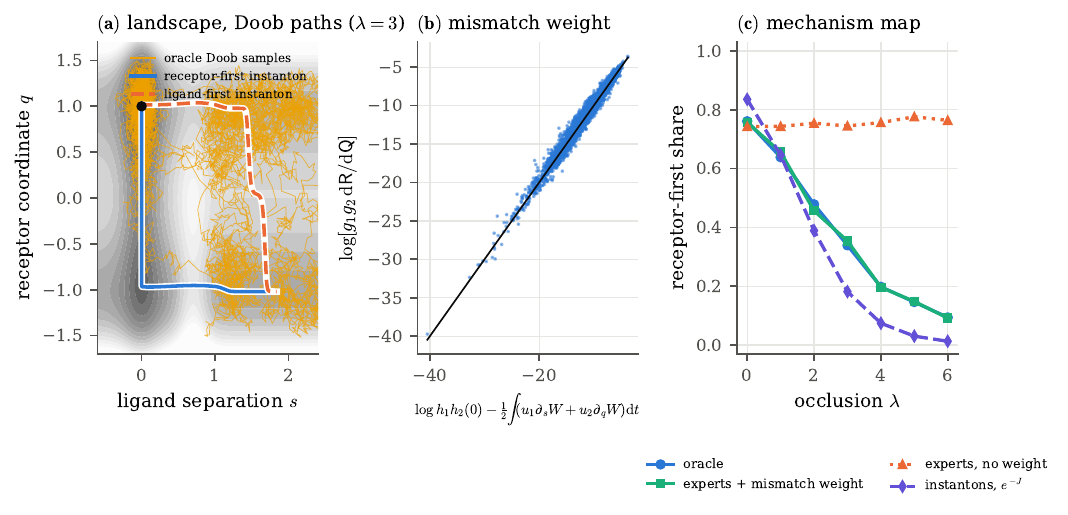}
\caption{\textbf{E1, ligand and receptor: with one explicit weight, experts built on the wrong reference reproduce the mechanism map.} (a) Potential $\Phi$ at $\lambda=3$, oracle Doob samples, and the receptor-first and ligand-first instantons. (b) Pathwise check of the mismatch weight~\eqref{eq:mol-residual}. (c) Receptor-first share versus occlusion $\lambda$: oracle, experts with and without the mismatch weight, and instanton prediction.}
\label{fig:mol}
\end{figure}

The molecule is the first rung of the ladder: two one-dimensional experts built on the wrong reference, plus one explicit weight, reproduce the mechanism map of the two-dimensional model. The map is the receptor-first share as a function of the occlusion $\lambda$. We use $G(s)=-5B(s)+2B_\ddagger(s)$ with $B=e^{-s^2/2(0.2)^2}$ and $B_\ddagger=e^{-(s-0.7)^2/2(0.15)^2}$ (a bound well $5\,k_BT$ deep and an exit barrier $2\,k_BT$ above the plateau), $u_0=3$, $\Delta=1$, $\mu=3$, $D_s=D_q=1$, horizon $T=3$, start bound and active at $(0,1)$, targets $g_1$ ($s>1.4$) and $g_2$ ($q<-0.3$) as smooth logistic indicators, and reflecting walls at $s\in[-0.8,3]$, $q\in[-2,2]$. The joint event has probability $Z=8.4\times10^{-4}$ at $\lambda=0$, falling to $2.2\times10^{-4}$ at $\lambda=6$. The individual experts are cheap: $h_1(0,s_0)=0.015$ and $h_2(0,q_0)=0.36$. A trajectory is classified as \emph{receptor first} if $q$ crosses zero before $s$ crosses the exit barrier at $s=0.7$. Fig.~\ref{fig:mol} shows the results.
\begin{itemize}
\item \emph{The mismatch weight} (panel b). Along paths of the nominal process, $\log[g_1g_2\,\dd\R/\dd\Q]$ and the right-hand side of Eq.~\eqref{eq:mol-residual} have correlation $0.99$; their median difference ($0.55$, $0.39$, $0.27$ for $\Delta t=2,1,0.5\times10^{-3}$) decreases like $\sqrt{\Delta t}$, the strong order of the pathwise It\^o expansion.
\item \emph{Interaction factorization.} At $\lambda=3$ a direct solution of the composed backward equation relative to the nominal process, with potential $\frac12(u_1\partial_sW+u_2\partial_qW)$, gives $h(0,x_0)=0.0600$ against $H/(h_1h_2)=0.0572$. The gap is a grid effect. It falls from $24\%$ to $5.0\%$ to $1.2\%$ as the grid spacing is halved from $0.04$ to $0.02$ to $0.01$ (second order). It does not change when the expert drifts are updated at every time step instead of every fifth.

\item \emph{Samplers.} The coupled reference retains $\ESS/N=0.03$--$0.2\%$. The experts with the mismatch weight retain $6$--$32\%$, decreasing with $\lambda$ because the weight grows with the coupling the experts did not see. Oracle Doob guidance retains $43$--$68\%$, limited by the time and grid interpolation of $\nabla\log H$.

\item \emph{Mechanism map} (panel c). The oracle receptor-first share falls from $0.76$ at $\lambda=0$ to $0.09$ at $\lambda=6$, crossing one half near $\lambda\approx2$. The experts with the mismatch weight reproduce it to within $0.02$ at every $\lambda$; \emph{without} the weight they report $0.74$--$0.78$ regardless of $\lambda$: the reference drift of the nominal process contains the occlusion, but the expert steering, built without it, overwhelms it. The instanton ratio reproduces the trend and the crossing but is too steep at large $\lambda$ ($0.01$ against $0.09$ at $\lambda=6$), again a prefactor effect at moderate noise.
\end{itemize}

\subsection{E2: a tracer behind a cylinder, two cameras, significant noise}\label{sec:eflow}

\begin{figure}[t]\centering
\includegraphics[width=\linewidth]{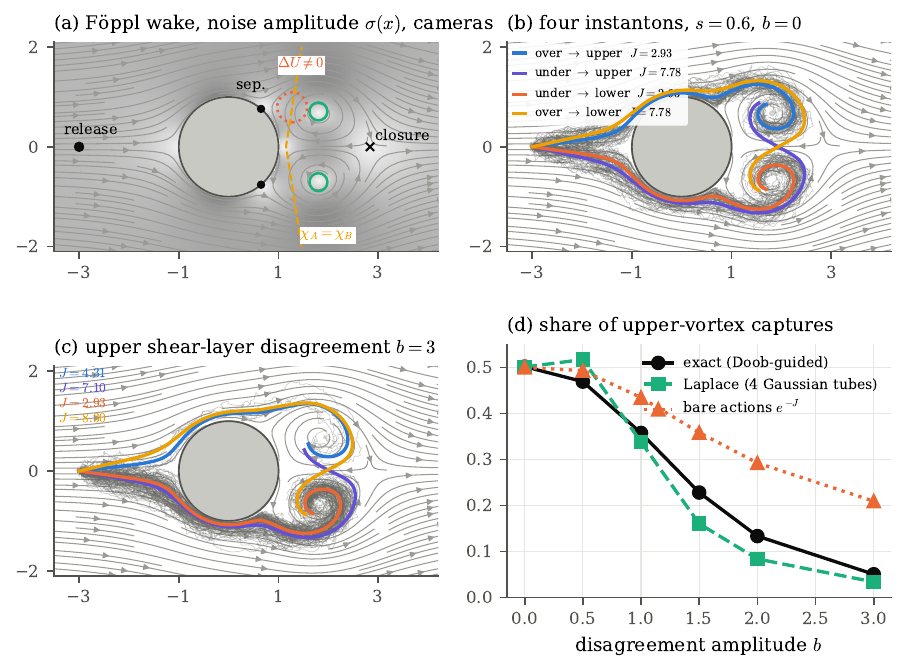}
\caption{\textbf{E2, cylinder: four competing instantons form a double Y, and disagreement in the upper shear layer reroutes captures to the lower vortex.} (a) Streamlines of the F\"oppl wake on the noise amplitude $\sigma(x)$ (gray scale, darker is noisier), separation points, closure point, vortex targets (green), the camera partition $\chi_A=\chi_B$ (dashed) and the disagreement in the upper shear layer (dotted). (b) The four instantons at $s=0.6$, $b=0$ with their actions, and target-distributed paths from the exact Doob process (gray): a double Y\@. (c) The same at $b=3$. (d) Share of upper-vortex captures versus disagreement: exact, Laplace (Gaussian tubes), and bare actions.}
\label{fig:flow}
\end{figure}

\begin{figure}[t]\centering
\includegraphics[width=\linewidth]{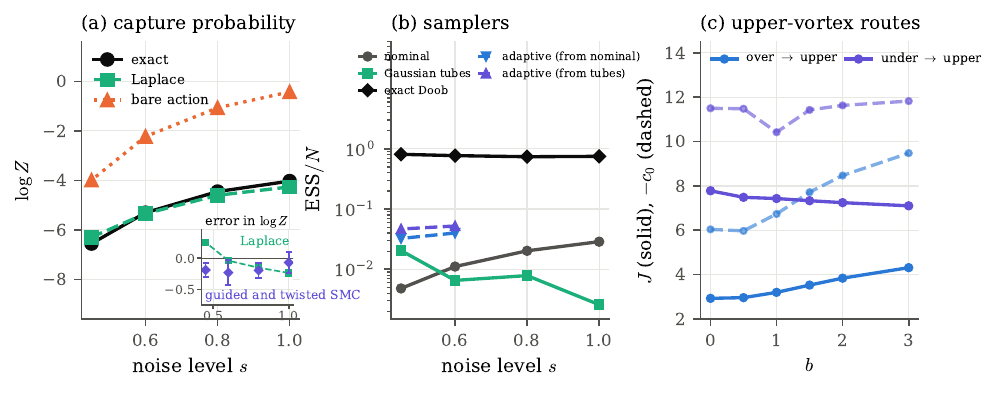}
\caption{\textbf{E2 versus noise: the dressed instantons price the capture, but Gaussian tubes guide it poorly.} (a) $\log Z$: exact, Laplace estimate from four Gaussian tubes, and the bare-action estimate $\log\sum_\ell e^{-J_\ell}$. Inset: error of $\log Z$ against the exact value, for the Laplace estimate and for guided and twisted sequential Monte Carlo ($b=0$; mean and SD over five seeds): resampling leaves the bias of a misshapen twisting function in place. (b) $\ESS/N$ of the nominal process, of the four-tube \emph{or} guide, of adaptive dressing after five rounds (from the nominal process or from the tubes), and of exact Doob guidance. (c) Action $J$ (solid) and Laplace exponent $-c_0$ (dashed) of the two routes into the upper vortex versus disagreement.}
\label{fig:flowres}
\end{figure}

The flow is the second rung: the disagreement penalty does not suppress captures but reroutes them, at significant noise, and the dressed instantons price the result. We use the model of Sec.~\ref{sec:flow} with release at $(-3,0)$, horizon $T=8$ (about two passages of the cylinder), $\Delta t=0.01$, noise levels $s\in\{1,0.8,0.6,0.45\}$ (at $s=1$ the noise amplitude ranges from $0.08$ at the stagnation points to $0.5$ on the shoulders, the top and bottom of the cylinder) and a disagreement $b\in[0,3]$ confined to the upper shear layer. The reference answer is the exact Doob process obtained from a Crank--Nicolson solution of the composed backward equation on a polar grid in $\log r$ and the polar angle with the anisotropic diffusion of Eq.~\eqref{eq:sigma-flow}. Doob-guided importance sampling with exact weights retains $\ESS/N=0.74$--$0.81$ and has relative error $0.3\%$. It agrees with the bare grid value to $0.03$ in $\log Z$ for $s\ge0.6$ (to $0.08$ at $s=0.45$, a grid effect).
 Capture is rare but not asymptotically so: $Z=1.8\times10^{-2}$ at $s=1$ and $1.4\times10^{-3}$ at $s=0.45$. At $b=0$ there is no penalty and $Z$ is the capture probability; for $b>0$ it is $Z_{\bb}[g]$, and the capture probability under the pooled law is $Z_{\bb}[g]/Z_{\bb}[1]$ (Sec.~\ref{sec:compose}). Figs.~\ref{fig:flow} and~\ref{fig:flowres} show the results.
\begin{itemize}
\item \emph{Four instantons, a double Y} (Fig.~\ref{fig:flow}b). For each vortex the minimum-action problem has two solutions: pass on the same side and slip into the vortex just behind the separation point, or pass on the other side, travel around the vortex on that side and cross the axis upstream of the closure point. All four share the trunk to the front stagnation point and branch twice. The same-side routes are cheaper ($J=2.93$ against $7.78$ at $s=0.6$), and the target-distributed (Doob) paths follow them, with a visible minority along the cross routes.

\item \emph{The bare action is not the answer; the dressed action nearly is} (Fig.~\ref{fig:flowres}a). Summing $e^{-J}$ over the four instantons misses $\log Z$ by $3.6$ at $s=1$ and $2.6$ at $s=0.45$: almost all of this is the volume of the fixed target window. The forward covariance $C_T$ of the linearized process along each same-side instanton gives a window factor $-\frac12\log\det(I+C_T/r_t^2)$ of $-4.09$, $-3.65$, $-3.11$ and $-2.67$ at $s=1$, $0.8$, $0.6$ and $0.45$, against Laplace corrections $c_0+J$ of $-3.76$, $-3.50$, $-3.11$ and $-2.30$; the correction from fluctuations along the path is at most $0.37$ on the same-side routes and about $-1$ on the cross routes. The discrete Gaussian dressing~\eqref{eq:riccati} (here in its continuous-time form, which includes the multiplicative-noise terms) gives $\sum_\ell e^{c_{0,\ell}}$ within $0.04$--$0.26$ of the exact $\log Z$ over the whole range. It is not uniformly improving as $s$ decreases, because the target window is fixed while the noise shrinks.

\item \emph{Route redistribution} (Fig.~\ref{fig:flow}c,d). Disagreement in the upper shear layer raises the action of the upper same-side route ($2.93\to4.31$ at $b=3$) and lowers the share of upper-vortex captures from $0.50$ to $0.05$. The capture probability under the pooled law, $Z_{\bb}[g]/Z_{\bb}[1]$, stays within a factor $1.3$ of its value at $b=0$. Here $Z_{\bb}[1]$ falls from $1$ to $0.58$, and $Z_{\bb}[g]$ alone falls by a factor $1.9$. The composition thus reroutes captures to the lower vortex rather than suppressing them. The penalty does the rerouting, not the change of drift. With the averaged drift $\bar b$ and no penalty, the upper share stays between $0.49$ and $0.52$ at every $b$. With the undisturbed drift $U$ and the penalty on, it falls to $0.07$ at $b=3$ ($1.6\times10^5$ paths per case). The full composition reproduces the oracle shares to within $0.01$.

 The Laplace estimates $e^{c_{0,\ell}}$ of the routes track the exact shares qualitatively, within a factor $1.6$ ($0.34$, $0.16$, $0.08$, $0.03$ against $0.36$, $0.23$, $0.13$, $0.05$ at $b=1$, $1.5$, $2$, $3$); ratios of bare actions are far too slow ($0.43$ to $0.21$). The cross route to the upper vortex becomes slightly cheaper as $b$ grows ($7.78\to7.10$) but does not overtake the same-side route in the range studied (Fig.~\ref{fig:flowres}c).

\item \emph{Samplers} (Fig.~\ref{fig:flowres}b; five-seed replications in Appendix~\ref{app:replications}). The nominal process with its exact weight has $\ESS/N$ falling from $2.8\%$ to $0.5\%$ as $s$ decreases, with little seed-to-seed scatter. Gaussian tubes around all four instantons are \emph{worse} than the nominal process at $s\ge0.6$ ($\ESS/N=0.2$--$0.3\%$) and nominally better only at $s=0.45$ ($1.0\pm0.7\%$). Their estimators are unbiased, but the weights are so heavy-tailed that in practice the estimates sit below the exact value in every seed at $s\le0.8$ (by $0.15$--$0.24$ in $\log Z$) and the reported $\ESS$ overstates their quality: the missing mass lives in rare, heavy weights that a run of $4\times10^4$ paths seldom sees. Comparing the tube with the oracle along the leading instanton shows why. Along the whole instanton, $c_n$ agrees with $\log h$ to within $0.2$. At the cylinder shoulder, however, the curvature of $\log h$ across the narrow entry into the vortex is about four times larger than the tube's. Inside the sheared vortices, target paths that lag or lead the instanton in phase are pulled the wrong way.
 Most of the weight variance is generated at these two places. Adaptive dressing (Sec.~\ref{sec:finite-dressing}) raises $\ESS/N$ to $3$--$5\%$ in five rounds, slightly better when started from the tubes than from the nominal process, still an order of magnitude below exact Doob guidance. In this geometry the instantons supply the routes and an accurate estimate, but an efficient sampler needs a guide that respects the flow geometry.

\item \emph{One route is not enough, and resampling does not repair the tube.} Two further guides and a sequential Monte Carlo baseline complete the picture (five seeds each, $s=0.6$ unless stated). A guide built on one instanton only, the upper same-side route at $b=0$, never visits the lower vortex. Its estimated upper share is $1.000$, and its estimate is $\log Z=-6.16\pm0.27$ against the exact $-5.31$. Its $\ESS/N=0.45\%$ is higher than that of the four-tube guide, and nothing in its own weights reveals the missing route.
 The pair of same-side tubes recovers the share ($0.53$) but not the level ($-5.51\pm0.28$). Feynman--Kac sequential Monte Carlo~\citep{skreta2025,singhal2025} with the nominal proposal and incremental weights $e^{-V\Delta t}$ is accurate at $b=2$ ($-5.83\pm0.08$ against $-5.86$) but never resamples there, because the penalty is mild ($Z_{\bb}[1]=0.61$) and the event is terminal, so it reduces to the nominal process. Twisted by the \emph{or} mixture of tubes, it resamples on average 40 to 48 times per run and inherits their weight tail: $-5.58\pm0.15$ at $b=0$, $-6.22\pm0.26$ at $b=2$, and $-6.72\pm0.07$ against $-6.55$ at $s=0.45$. Resampling does not repair a Gaussian twisting function. Guiding the proposal by the tube mean shift as well, which removes the degeneracy in the grid (Sec.~\ref{sec:egrid}), does not help here. At $b=0$ it gives $-4.10\pm0.17$, $-4.65\pm0.12$, $-5.54\pm0.20$ and $-6.74\pm0.11$ against the exact $-4.03$, $-4.46$, $-5.31$ and $-6.55$ at $s=1$, $0.8$, $0.6$ and $0.45$; across the disagreement scan at $s=0.6$ its seed-to-seed scatter grows to $0.3$--$0.9$, while the final $\ESS/N$ stays at $0.5$--$1$ and says nothing of the error. Widening the twisting function along the phase of the vortices, an \emph{or} mixture over copies of each tube shifted by up to $\pm0.2$ in time, brings $s=0.6$, $b=0$ to $-5.46\pm0.08$; wider shifts remove the bias on average but scatter by $0.4$--$0.9$. The contrast with the grid locates the difficulty. There the twisting function is right locally and the problem is the number of noise variables, which resampling handles; here the twisting function has the wrong shape at the shoulder and in phase, and resampling cannot add what the twisting function never proposes.
\end{itemize}


\subsection{E3: transformer trips in the nine-bus power grid after an AI-training burst}\label{sec:egrid}

\begin{figure}[t]\centering
\includegraphics[width=\linewidth]{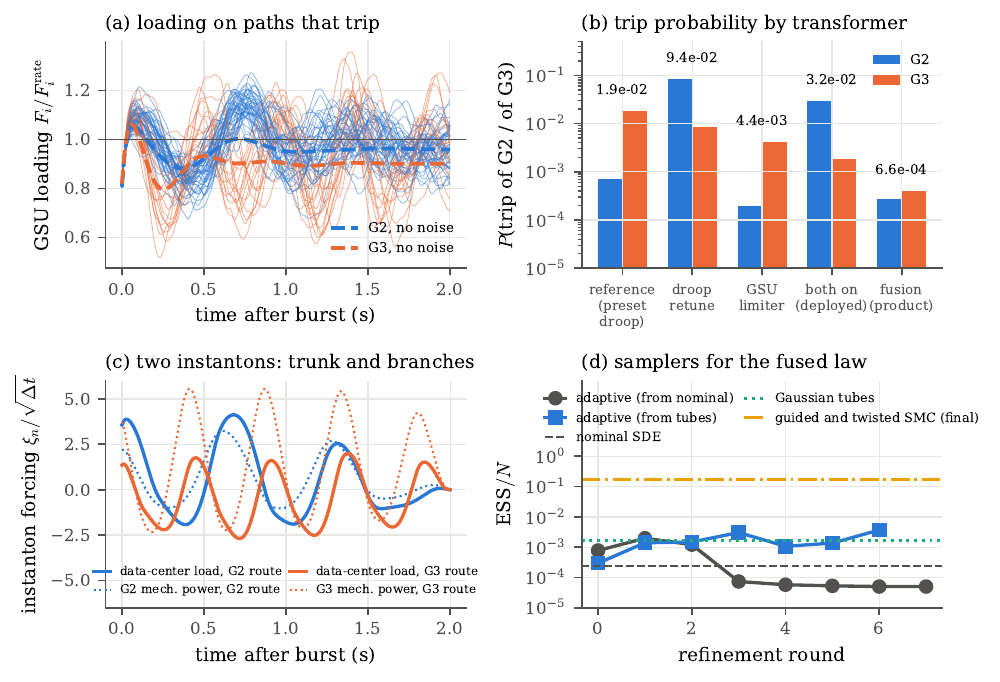}
\caption{\textbf{E3, nine-bus grid after a $150$\,MW AI-training burst: fusing the two corrections makes a trip far rarer than under either.} (a) GSU loading of G2 and G3 without noise (dashed) and along target-distributed trajectories that trip (thin; blue G2, orange G3). (b) Probability that each transformer trips under the reference, each correction, both corrections switched on (deployed), and their fusion, the last normalized by $Z_{(1,1)}[1]$. (c) Noise forcing of the two instantons in the data-center channel (solid) and in the mechanical-power channel of the tripping generator (dotted). (d) $\ESS/N$ of samplers for the fused law: nominal SDE, tilted Gaussian tubes, and adaptive dressing started from the nominal process or from the tubes; dash-dotted, the final $\ESS/N$ of guided and twisted SMC (mean of five seeds).}
\label{fig:grid}
\end{figure}

The power grid example is the top rung: fusing the two corrections makes a transformer trip far rarer than under either, and the instantons have to price the trip and help sample it. We use the model of Sec.~\ref{sec:grid} with $T=2$\,s after the burst and $\Delta t=2$\,ms; parameters are listed in Appendix~\ref{app:numerics}. Without noise the burst drives both GSU transformers just above rating for a fraction of a second (peak loading $1.05$ and $1.06$) and neither trips. With noise, trips happen, and the five laws give very different answers (Fig.~\ref{fig:grid}b; $10^5$ trajectories each, $4\times10^5$ for the composition, all with exact weights).
\begin{itemize}
\item \emph{The composition makes the event rare.} The probability that G2 or G3 trips is $1.9\times10^{-2}$ under the reference (preset droop), $9.4\times10^{-2}$ with the droop retune (which shifts the burden to G2: $91\%$ of trips are now at G2), and $4.4\times10^{-3}$ with the limiter. With both corrections simply switched on (the deployed law $\Q_{\bar b}$, no weight) it is $3.2\times10^{-2}$, $94\%$ of it at G2. The two corrections are strongly incompatible after the burst: on typical paths the frequency of G2 dips while its transformer is near rating, so they push in opposite directions and the interaction~\eqref{eq:grid9-V} is positive (median $\int_0^TV\,\dd t=8.9$). Their compatibility is $Z_{(1,1)}[1]=\E_\R[\ell_1\ell_2]=7.6\times10^{-4}$, and the trip probability under the fused law is $Z_{(1,1)}[g]/Z_{(1,1)}[1]=(6.6\pm0.4)\times10^{-4}$ ($4\times10^5$ further paths, which give $\log Z_{(1,1)}[g]=-14.49$, consistent with the main run): $28$ times rarer than under the reference, $7$ times rarer than under the limiter alone, $140$ times rarer than under the droop retune, and $48$ times rarer than with both corrections switched on. The fused law is not ``both corrections on'': it favors the histories in which the two corrections agree, and on those no transformer trips.

\item \emph{Competing instantons with a short trunk} (Fig.~\ref{fig:grid}c). One instanton per transformer: $J=16.7$ for G2 and $17.4$ for G3, nearly degenerate. Both begin with an upward surge of the data-center load in the first $0.1$\,s; afterwards their forcings separate into oscillations of opposite phase that pump the swing mode of G2 or of G3. The integrated interaction makes up most of the G2 action ($10.4$, against a noise cost of $6.1$) but less of the G3 action ($6.5$, against $10.7$).
The G2 route is cheap in noise but runs into the conflict of the two corrections. The G3 route avoids the conflict and pays in noise. Measured against typical paths, which pay a median $8.9$ in interaction, the G2 route pays $1.5$ more and the G3 route $2.4$ less. The exact trip shares are close to even ($0.41$--$0.54$ for G2 across estimators), against $0.66$ from the ratio of bare actions and $0.54$ from the dressed instantons.

\item \emph{Beyond weak noise, the dressed instantons price the trip.} The bare action gives $\log Z_{(1,1)}[g]\approx-16.3$ against the exact $-14.4$. The Laplace estimate from the discrete Gaussian tubes~\eqref{eq:riccati} gives $-15.3$ and a G2 share of $0.54$, inside the exact range. (These are estimates of $Z_{(1,1)}[g]$; the normalization is computed separately and does not enter the comparison.) Both instantons are minima of the discrete action: its Hessian in the $6000$ noise variables is positive definite (smallest eigenvalue $0.11$ for G2 and $0.06$ for G3), and the Laplace estimate computed directly from that Hessian agrees with the recursion to $2\times10^{-3}$. To see whether the remaining $0.9$ units are a finite-noise effect, we scale the generator and load noise by $s$ at fixed trip threshold (Table~\ref{tab:gridscan}), with the sequential Monte Carlo sampler described below as the reference, since brute force cannot reach the smaller $s$. A multi-start search ($17$ initial guesses per route at $s=1$) finds no further minima, so the gap is not a missing route. The bare action stays $1.6$--$1.8$ units off at every $s$, as a missing fluctuation prefactor should, and overweights G2. The Laplace estimate follows the route split as it moves to G2, and its gap closes as $s^2$, the order of the first correction beyond the Laplace approximation: $0.87$, $0.40$ and $0.18$ units at $s=1$, $0.7$ and $0.5$. At $s=1$ about a quarter of it comes from the trip indicator, which is a soft half-space in the heat state rather than a Gaussian. We keep the Gaussian dressing in all other directions and integrate the indicator exactly along the heat state. This gives $-15.1$. A family of dressed instantons conditioned on the heat state gives the same value, so the fluctuation prefactor hardly changes along the event coordinate.
 At smaller $s$ the instantons stop short of the threshold and this part vanishes. Once dressed, the instantons price the composed event, to within a factor of $2.5$ at the baseline noise and more closely at weaker noise.

\item \emph{Samplers} (Fig.~\ref{fig:grid}d; five-seed replications in Appendix~\ref{app:replications}). Brute-force sampling of the nominal SDE with its exact weight retains $\ESS/N=(1.0\pm0.7)\times10^{-3}$ and gives $\log Z=-14.44\pm0.10$ across seeds, consistent with the main run (about $10^2$ effective samples per run; these are estimates of $\log Z_{(1,1)}[g]$). The tilted Gaussian tubes, an \emph{or} mixture over both instantons, retain about as much, $(1.7\pm1.7)\times10^{-3}$. However, four of five seeds give $-14.7$ to $-15.0$, and the fifth gives $-13.8$, where one path carries most of the weight. As in E2, the guide misses part of the weight tail, here mostly on the G3 side, and the exact weights reveal this only across replications.
 Adaptive dressing started from the nominal process collapses after two rounds: with a handful of effective samples the fitted feedback runs away, a known failure mode of cross-entropy methods without a good start. Started from the tubes, with open-loop rounds first and a monotone acceptance rule, it stays at $\ESS/N=(1$--$4)\times10^{-3}$ and gives $\log Z=-14.3$ to $-14.8$, consistent with brute force. In this rare regime the instantons are what make an adaptive sampler possible at all, but an affine feedback is too poor a family to reach high efficiency.

\item \emph{Guided and twisted SMC samples the trip.} Resampling along time removes the degeneracy. We run guided and twisted Feynman--Kac SMC\@. The tube mean shift is the proposal, the logarithm of the tube mixture is the twisting function, and systematic resampling takes place whenever the effective sample size falls below half. The sampler needs only $9$ to $12$ resamplings over the $1000$ steps and ends at $\ESS/N=0.15$--$0.22$ at $s=1$ ($0.11$--$0.26$ over the three noise levels).
 It gives $\log Z=-14.47\pm0.17$ and a G2 share of $0.49\pm0.06$ (five seeds of $4\times10^4$ particles), consistent with brute force, and $-31.87\pm0.03$ and $-62.95\pm0.24$ at $s=0.7$ and $0.5$, where brute force fails and the one-shot tube guide scatters by up to $0.26$ between seeds. A one-shot Gaussian proposal built from the full Hessian in the $6000$ noise variables does worse than the tubes ($\log Z=-16.7\pm0.3$, $\ESS/N=2\times10^{-3}$): the dressing prices the trip but cannot sample it in one shot. Used as twisting functions along time, the same instantons can.
\end{itemize}

\begin{table}[t]\centering\small
\caption{\textbf{E3 at three noise levels.} Generator and load noise scaled by $s$, trip threshold fixed. Estimates of $\log Z_{(1,1)}[g]$ from the bare actions ($\log\sum_\ell e^{-J_\ell}$), from Gaussian dressing of both instantons (Laplace, Eq.~\eqref{eq:riccati}), from the same dressing with the trip indicator integrated exactly along the heat state, and from guided and twisted sequential Monte Carlo (SMC) with exact weights; and the share of trips at G2.}\label{tab:gridscan}
\begin{tabular}{cccccccc}
\toprule
& \multicolumn{4}{c}{$\log Z_{(1,1)}[g]$} & \multicolumn{3}{c}{share of trips at G2}\\
\cmidrule(lr){2-5}\cmidrule(lr){6-8}
$s$ & bare & Laplace & + event integral & SMC & bare & Laplace & SMC\\
\midrule
$1$ & $-16.29$ & $-15.34$ & $-15.09$ & $-14.47\pm0.17$ & $0.66$ & $0.54$ & $0.49\pm0.06$\\
$0.7$ & $-33.50$ & $-32.27$ & $-32.22$ & $-31.87\pm0.03$ & $0.80$ & $0.70$ & $0.70\pm0.05$\\
$0.5$ & $-64.59$ & $-63.13$ & $-63.13$ & $-62.95\pm0.24$ & $0.96$ & $0.92$ & $0.93\pm0.02$\\
\bottomrule
\end{tabular}
\par\smallskip\parbox{0.92\linewidth}{\footnotesize Instanton actions $J$: $16.72$ and $17.36$ (G2, G3) at $s=1$, $33.72$ and $35.12$ at $s=0.7$, $64.64$ and $67.71$ at $s=0.5$. SMC: mean $\pm$ SD over five seeds of $4\times10^4$ particles. At $s=1$ brute force gives $-14.44\pm0.10$ (Appendix~\ref{app:replications}); at the smaller $s$ the one-shot tube guide gives $-31.93\pm0.26$ and $-63.04\pm0.07$.}
\end{table}

\subsection{What the experiments establish}
Table~\ref{tab:claims} lists each claim of Secs.~\ref{sec:compose}--\ref{sec:sampling}, the experiment that tests it, and the outcome.

\begin{table}[tbp]\centering\small
\begin{tabularx}{\linewidth}{@{}>{\raggedright\arraybackslash}p{.31\linewidth}>{\raggedright\arraybackslash}p{.12\linewidth}>{\raggedright\arraybackslash}X@{}}\toprule
\textbf{Claim} & \textbf{Test} & \textbf{Outcome}\\\midrule
Nominal SDE + weight is exact, Eq.~\eqref{eq:mainfactor} & E0 & discrete identity to $2\times10^{-14}$\\
Implied objective, Lemma~\ref{lem:implied} & E1 & mismatch weight: corr.\ $0.99$, $O(\sqrt{\Delta t})$\\
Interaction factorization, Prop.~\ref{prop:factor} & E0, E1 & $0.18\%$ (E0), $1.2\%$ at grid spacing $0.01$ (E1; second order in the grid)
\\
Disagreement penalty moves routes & E2 & upper share $0.50\to0.05$; Laplace tracks it, bare actions do not; the penalty alone gives $0.50\to0.07$, the drift change alone none; capture probability within a factor $1.3$\\
Orthogonal experts need no correction potential; reference mismatch is priced exactly & E1 & mechanism map reproduced only with the mismatch weight\\
Uncorrected nominal process is a poor proposal & E0 & worse than the reference ($\CV^2\approx2\times10^2$ vs.\ 60)\\
Approximating only the remainder suffices & E0 & first cumulant: $\CV^2\approx0.5$\\
Composition can make an event much rarer than either expert & E3 & trip probability $6.6\times10^{-4}$ vs.\ $4\times10^{-3}$--$9\times10^{-2}$ under each correction, $3\times10^{-2}$ deployed\\ Branching (Y) instantons & E2, E3 & shared surge trunk (E3); double Y around the cylinder (E2)\\
Gaussian dressing beyond weak noise & E2, E3 & Laplace within $0.3$ of $\log Z$ (E2); in E3 bare action off by $1.6$--$1.8$ at all $s$, Laplace by $0.87$, $0.40$, $0.18$ at $s=1$, $0.7$, $0.5$ (as $s^2$); in E2 the bare-action gap is mostly the target-window volume\\
Adaptive dressing & E2, E3 & needed and initialized by instantons in E3; $\ESS/N$ $3$--$5\%$ vs.\ $74$--$81\%$ for exact Doob (E2)\\
Competing instantons and their dominance & E1, E2, E3 & right ordering in E1 and E2; E3 routes nearly degenerate (bare ratio $0.66$ vs.\ $0.41$--$0.54$ for G2); prefactors needed at finite noise\\
Floor of delayed steering, Eq.~\eqref{eq:energy} & E0 & bound respected\\
Single-route guides miss a route silently & E2 & one-tube guide: upper share $1.000$, $\log Z$ low by $0.85$, higher ESS than the four-tube guide\\
SMC with instanton twisting functions & E2, E3 &
 no resampling needed for the penalty; tube-twisted SMC inherits the tubes' weight tail (E2, nominal proposal); with the tube mean shift as proposal, final $\ESS/N=0.11$--$0.26$ over the three noise levels and agreement with brute force (E3), against $10^{-3}$ for one-shot guides; the same guided and twisted SMC stays biased by $0.07$--$0.23$ or scattered in E2, where the twisting function has the wrong shape\\
The composed law needs its own normalization & E2, E3 & $Z[1]=7.6\times10^{-4}$ (E3) and down to $0.58$ (E2); probabilities are $Z[g]/Z[1]$\\
\bottomrule\end{tabularx}
\caption{\textbf{Claims and tests.} Each claim of Secs.~\ref{sec:compose}--\ref{sec:sampling}, the experiment that tests it against an independent answer, and the outcome, negative results included.}\label{tab:claims}
\end{table}

\section{Discussion}\label{sec:discussion}
\subsection{Relation to prior work}
Every ingredient is classical: likelihood ratios between diffusions and Girsanov reweighting~\citep{oksendal2003}, Feynman--Kac formulas~\citep{delmoral2004}, Doob transforms and their role in conditioned and large-deviation dynamics~\citep{doob1957,chetrite2015}, path-integral and linearly solvable control~\citep{kappen2005,todorov2009}, Freidlin--Wentzell instantons and their numerics~\citep{freidlin2012,e2004,grafke2015,grafke2019,grafke2024}, fluctuation prefactors from matrix Riccati equations~\citep{schorlepp2021,bouchet2022}, instanton-based importance sampling and sharp tail estimates at finite noise~\citep{ebener2019,schorlepp2023,tong2023}, and feedback importance sampling from Hamilton--Jacobi (sub)solutions~\citep{dupuis2007,vandeneijnden2012,hartmann2012,nusken2021}. In power grids, instantons and large deviations identify the most likely fluctuations that overload lines or desynchronize generators~\citep{chertkov2011,nesti2018,hindes2019}. Path reweighting is also standard in molecular simulation, from transition path sampling~\citep{dellago1998} to maximum caliber~\citep{presse2013,bolhuis2021,bolhuis2023}. In generative modeling, products of experts~\citep{hinton2002} have been revived as compositions of pretrained diffusion models through score sums, guidance and sequential Monte Carlo corrections~\citep{ho2022,du2023,skreta2025,skreta2025superdiff}. Ratios of path measures also enter there, as estimators of the densities to be multiplied~\citep{he2026rne}. This line of work includes the choice of stable proposal dynamics among weighted SDEs for such products~\citep{kim2026selecting} and Feynman--Kac steering with resampling~\citep{singhal2025}. Those works compose \emph{endpoint} distributions in an artificial denoising time. Here the objects are laws of complete trajectories in physical time, and the reference is a physical model rather than a noise schedule.
 Todorov's compositionality~\citep{todorov2009} already gives the exact \emph{or} rule for Doob experts. In entropy-regularized reinforcement learning, value functions of combined tasks have been composed approximately~\citep{haarnoja2018,vanniekerk2018}, and a learned divergence correction recovers the optimal composed policy~\citep{hunt2019}; the remainder $h=H_{\bb}/\prod_kh_k^{\beta_k}$ of Proposition~\ref{prop:factor} plays the role of that correction for path laws in continuous time. The treatment of \emph{multiplication} is specific to the present work. We identify which part of the composed backward problem the cached experts already solve (Proposition~\ref{prop:factor}) and when the remainder is trivial (Corollaries~\ref{cor:orth}--\ref{cor:disagree}). We also show how a drift's implied objective governs semantics and integrability (Lemma~\ref{lem:implied}), and how competing instantons of the composed action organize sampling.

\subsection{The interaction of reused experts}

The thesis was that cached experts can be reused at query time so that exact composition is numerically accessible, with competing instantons guiding a cheap finite-noise sampler. The experiments support a sharper and partly sobering version. Composition itself is exact and cheap, and the experts do carry most of the information: in E0 the nominal process performs half of the required steering in relative-entropy terms, and in E1 the two one-dimensional experts plus an explicit weight reproduce the mechanism map of the two-dimensional model. But the \emph{uncorrected} nominal process is not a good importance-sampling proposal, and can be worse than the reference. An approximation of the \emph{interaction} makes reuse pay, and in E0 this approximation can be as crude as a first cumulant.
 Read along the ladder of Sec.~\ref{sec:demos}, the three examples give three answers to the question of what is left after reuse. In the molecule, nothing is left that needs a backward solve: the experts and one explicit weight reproduce the mechanism map. In the flow, a disagreement penalty is left. The instanton picture with Gaussian dressing prices it well enough to predict how captures are rerouted, even at significant noise. However, the Gaussian tubes are poor importance-sampling guides there, alone or inside an SMC sampler. In the grid, an interaction is left. The instantons resolve it into competing routes. Once dressed, they price it to within a factor of $2.5$ at the baseline noise. The exact weights remove that factor. The same instantons also sample the trip when they twist an SMC sampler rather than act as a one-shot guide. The final effective sample size is $11$--$26\%$ over the three noise levels ($15$--$22\%$ at the baseline noise). The exact weights also expose what the instanton picture hides: the two corrections are nearly incompatible, $Z_{(1,1)}[1]\approx8\times10^{-4}$, so about half of $-\log Z_{(1,1)}[g]$ is the normalization of the fused law rather than the rarity of the trip. In all three, exact weights are what make each statement checkable.
 Sampling a rare event of the composition takes three steps: (1) instantons locate and price it, (2) tubes dress the instantons into a guide, and (3) sequential Monte Carlo with exact weights samples around them. This paper focuses on step (a) and develops it in full. The tube is chosen Gaussian. This choice suffices in the grid but not in the flow, where the tube has to be designed for the specific geometry of the problem.

\subsection{Limitations and next steps}
\begin{itemize}
\item \emph{Common noise.} Continuous-time products require experts with the reference noise; models with different diffusion matrices can only be composed as finite-step kernels, with their own convergence study (Appendices~\ref{app:discrete} and~\ref{app:limits}). This is the obstacle for multi-particle sampling in random flows.

\item \emph{Model fidelity.} Exact weights certify correctness with respect to the specified reference and experts, not with respect to a real molecule, fluid or grid. The molecular example uses a parametric free-energy profile and a hypothetical receptor coordinate. Measured grid frequency fluctuations have heavy tails, unlike our Gaussian load noise~\citep{schafer2018}.

\item \emph{Statistics.} The sampler comparisons of E2 and E3 were repeated with five seeds (Appendix~\ref{app:replications}), and both include sequential Monte Carlo. CPU-normalized comparisons, including the cost of instanton optimization and guide construction, are still to be done.

\item \emph{Beyond Gaussian dressing.} The flow experiment shows a large gap between the best Gaussian guides (tubes, adaptive affine feedback) and exact Doob guidance. Sequential Monte Carlo does not close it: resampling removes the degeneracy that comes from many noise variables (grid), not the error of a twisting function with the wrong shape (flow). Closing it needs guides that respect the geometry of the problem---streamline coordinates, separatrices~\citep{haller2015}, mixtures over soft modes---or learned backward functions; the instantons and their tubes are natural initial conditions and diagnostics for such learning.

\item \emph{Scale-up.} The three demonstrations have natural successors: dcTMD- or Markov-state-model-derived reduced models with route-specific friction~\citep{wolf2020,wolf2023,plattner2015}; measured particle-tracking data in shedding wakes, and cloud-level statistics~\citep{chertkov2026ellipsoid,ettel2026}; and the IEEE 39-bus and Western Electricity Coordinating Council (WECC) systems with distributed droop and transformer-overload logic~\citep{almada2027}.

\item \emph{Learned experts.} With a deep ensemble of learned drifts of the same dynamics, consensus gives the disagreement penalty $\frac12\sum_k\beta_k\norm{\theta_k-\bar\theta}^2$, the ensemble variance in noise units; instantons of the consensus law are repelled from regions where the models disagree. This addresses a familiar failure of rare-event search in learned models---the optimizer finds model error instead of physics---and is a natural next application.
\end{itemize}

\subsection{Conclusions}

Reference-based composition turns the reuse of stochastic models into multiplication. The product of path experts is a nominal SDE with an explicit weight, and its exact sampler factorizes into what the experts already know and what none of them knows: their interaction. Rare events of the composition are organized by competing instantons. Once dressed, the instantons price the event in both of our significant-noise examples. As twisting functions of an SMC sampler, they sample it in the grid. Exact weights make every estimate checkable.
 The three demonstrations show the interaction in three roles: a weight that corrects a wrong reference, a penalty that reroutes rare captures, and a pairwise interaction that makes a transformer trip far rarer than under either correction alone. Designing beyond-Gaussian tubes that respect the geometry of a flow is the step left open.

\paragraph{Acknowledgments.} The author thanks Hamidreza Behjoo for early discussions, in 2025, of the ideas behind products of path experts. Language models were used to assist in drafting and editing the text and in writing and running the numerical experiments; the author is responsible for all content.

\appendix
\section{Path-space likelihood algebra}\label{app:algebra}
Fix $x_0$ and let $\Pp_k$ differ from $\R$ only by the adapted drift $\sigma\theta_k$. Assume Novikov's condition, or another sufficient condition, for each stochastic exponential and for the combined one. With $W$ the Brownian motion under $\R$, $\ell_k$ is given by Eq.~\eqref{eq:girsanov}, and
\begin{align}
\prod_k\ell_k^{\beta_k}
&=\exp\Big[\int_0^T\bar\theta^\top\dd W_t-\frac12\int_0^T\norm{\bar\theta}^2\dd t\Big]
\exp\Big[-\frac12\int_0^T\Big(\sum_k\beta_k\norm{\theta_k}^2-\norm{\bar\theta}^2\Big)\dd t\Big]
=\frac{\dd\Q_{\bar b}}{\dd\R}\,e^{-\int_0^TV_{\bb}\dd t},
\end{align}
which is Eq.~\eqref{eq:mainfactor}. For two experts and $\bb=(1,1)$, $V_{(1,1)}=-\theta_1^\top\theta_2$, hence $\dd\Q_{b_0+\sigma(\theta_1+\theta_2)}/\dd\R=\ell_1\ell_2\exp[-\int_0^T\theta_1^\top\theta_2\dd t]$: adding forces and multiplying relative likelihoods are different operations. With $\sigma=\sqrt\varepsilon\sigma_0$ and $u_k=\sigma\theta_k$, $\theta_k^\top\theta_j=\varepsilon^{-1}u_k^\top a_0^{-1}u_j$ when $a_0$ is invertible. If $\theta_1=\theta_2\ne0$, fusion gives $V=-\norm{\theta_1}^2<0$, whereas consensus $(\alpha,1-\alpha)$ gives $V=\frac12\alpha(1-\alpha)\norm{\theta_1-\theta_2}^2\ge0$, which vanishes in this case: the correction potential is a change-of-measure term, not a physical cost, and its sign depends on the operation.

\paragraph{Degenerate noise.} When $\sigma$ is not invertible (e.g.\ the swing equation, with noise on $\omega$ only), drift changes must lie in the range of $\sigma$, and $\theta_k$ is defined canonically by the pseudoinverse, $\theta_k=\sigma^+(b_k-b_0)$. A drift change outside the range makes the expert law singular with respect to the reference.

\paragraph{Initial ensembles.} If $X_0$ is random and the experts use different initial laws $\mu_k$, the product contains the factor $\prod_k(\dd\mu_k/\dd\mu_0)^{\beta_k}$, and the exact Doob process reweights the initial law by $h(0,x)$.

\section{Doob transform and variational characterization}\label{app:doob}
Under the assumptions of Sec.~\ref{sec:interaction}, It\^o's formula and Eq.~\eqref{eq:backward} give, under $\Q_{\bar b}$,
\[
\dd\Big(e^{-\int_0^tV\dd s}\,h(t,X_t)\Big)=e^{-\int_0^tV\dd s}\,\nabla h(t,X_t)^\top\sigma\,\dd W_t .
\] After division by $h(0,x_0)$ this is the density process of the weighted law, and Girsanov's theorem shifts the drift by $a\nabla\log h$, which proves Eq.~\eqref{eq:backward} and $Z=h(0,x_0)$. The variational identity
\begin{equation}
-\log\E_{\Q_{\bar b}}e^{-A}=\inf_{\Pp\ll\Q_{\bar b}}\big\{\E_\Pp A+\KL(\Pp\|\Q_{\bar b})\big\},\qquad A=\int_0^TV\dd t-\log g(X_T),
\end{equation}
identifies the weighted law as the unique minimizer when the relative entropy is finite. If each $\Pp_k$ is itself the Doob law of a cost $A_k$ relative to $\R$, its likelihood ratio is $e^{-A_k}/\E_\R e^{-A_k}$, and $\bb=(1,\dots,1)$ recovers the combined cost $\sum_kA_k$ without a second copy of the reference. For $\sum_k\beta_k=1$ and $C\equiv1$, minimizing $\sum_k\beta_k\KL(\Q\|\Pp_k)$ gives the normalized geometric product.

\section{Discrete-time kernels and different covariances}\label{app:discrete}
Let $K_0(x'|x)$ and $K_k(x'|x)$ be one-step kernels with densities with respect to a common dominating measure (time is discrete; the state space may be continuous), and set $\widetilde K_{\bb}=K_0\prod_k(K_k/K_0)^{\beta_k}$. The unnormalized path measure on $N$ steps is $\prod_n\widetilde K_{\bb}(x_{n+1}|x_n)$, \emph{not} the product of locally normalized kernels. With $h_N=g$ and $h_n(x)=\int\widetilde K_{\bb}(x'|x)e^{-U_n(x,x')}h_{n+1}(x')\dd x'$, the kernel $K^\star_n=\widetilde K_{\bb}e^{-U_n}h_{n+1}/h_n$ is normalized and its $N$-step law is exactly the global product: a factor-graph backward message. This holds for experts with different covariances as well; such products need not converge to an absolutely continuous continuous-time law, and their time-step dependence must be measured. For scalar common variance $\sigma^2\Delta t$ and expert means $x+(b_0+u_k)\Delta t$, completing the square gives
\begin{equation}
\widetilde K_{\bb}(x'|x)=K_{b_0+\sum_k\beta_ku_k}(x'|x)\exp\Big[-\frac{\Delta t}{2\sigma^2}\Big(\sum_k\beta_ku_k^2-\Big(\sum_k\beta_ku_k\Big)^2\Big)\Big],
\end{equation}
the discrete form of Eq.~\eqref{eq:mainfactor} (Fig.~\ref{fig:onestep}b). The second factor depends only on the departure state, so the identity is exact at every $\Delta t$.

\section{Proofs of the composition results}\label{app:proofs}
\paragraph{Lemma~\ref{lem:implied}.} Under $\R$, It\^o's formula gives
\[
\psi_k(T,X_T)-\psi_k(0,x_0)=\int_0^T(\partial_t+\cL_{b_0})\psi_k\,\dd t+\int_0^T(\sigma^\top\nabla\psi_k)^\top\dd W_t .
\]
Substituting the stochastic integral into $\log\ell_k$ and using $e^{-\psi}(\partial_t+\cL_{b_0})e^{\psi}=(\partial_t+\cL_{b_0})\psi+\frac12\norm{\sigma^\top\nabla\psi}^2$ gives Eq.~\eqref{eq:implied}. Replacing $b_0$ by $b_0+\Delta$ changes the operator $\cL_{b_0}$ by $\Delta\cdot\nabla$, hence $V_k$ by $\Delta\cdot\nabla\psi_k$.

\paragraph{Droop, Eq.~\eqref{eq:droop-implied}.} Here $\sigma=(0,\sigma_P/M)^\top$, $b_0=(\omega,f/M)$ with $f=P-D\omega-K\sin\delta$, and $\theta_1=-k_\omega\omega/\sigma_P=\sigma^\top\nabla\psi_1$ with $\psi_1=-k_\omega M\omega^2/2\sigma_P^2$. Then $\cL_{b_0}\psi_1=-\frac{k_\omega}{\sigma_P^2}\,\omega f-\frac{k_\omega}{2M}$ and $\frac12\theta_1^2=\frac{k_\omega^2\omega^2}{2\sigma_P^2}$, so
\[
V_1=-\frac{k_\omega}{\sigma_P^2}\,\omega(P-K\sin\delta)+\frac{k_\omega}{\sigma_P^2}\Big(D+\frac12k_\omega\Big)\omega^2-\frac{k_\omega}{2M}.
\]
Using $\omega(P-K\sin\delta)\,\dd t=\dd(P\delta+K\cos\delta)$ along paths and inserting $V_1$ and $\psi_1$ into Eq.~\eqref{eq:implied} gives Eq.~\eqref{eq:droop-implied}.

\paragraph{Molecule, Eq.~\eqref{eq:mol-residual}.} The experts are Doob transforms of the uncoupled reference with $V_k=0$ and $h_k(T)=g_k$. Under the coupled reference the drift differs by $\Delta=-(k_BT)^{-1}\mathsf D\nabla W$, with $\mathsf D=\mathrm{diag}(D_s,D_q)$ and $a=2\mathsf D$; hence $\Delta\cdot\nabla\psi_k=-u_k\cdot\nabla W/2k_BT$ with $u_1=2D_s\partial_s\log h_1$, $u_2=2D_q\partial_q\log h_2$. By the lemma $\ell_1\ell_2=\frac{g_1g_2}{h_1h_2(0)}\exp[\frac{1}{2k_BT}\int(u_1\partial_sW+u_2\partial_qW)\dd t]$, and since $\theta_1\cdot\theta_2=0$, $\dd\Q_{b_0+u_1+u_2}/\dd\R=\ell_1\ell_2$; dividing $g_1g_2$ by it gives Eq.~\eqref{eq:mol-residual}.

\paragraph{Proposition~\ref{prop:factor}.} Put $\Lambda=\prod_kh_k^{\beta_k}$, so that $\sigma^\top\nabla\log\Lambda=\bar\theta$ and $b_0+a\nabla\log\Lambda=\bar b$. From $(\partial_t+\cL_{b_0})\log h_k=V_k-\frac12\norm{\theta_k}^2$,
\[
\frac{(\partial_t+\cL_{b_0})\Lambda}{\Lambda}=\sum_k\beta_k\Big(V_k-\tfrac12\norm{\theta_k}^2\Big)+\tfrac12\norm{\bar\theta}^2=\sum_k\beta_kV_k-V_{\bb}.
\]
The product rule $(\partial_t+\cL_{b_0})(\Lambda\varphi)=\varphi(\partial_t+\cL_{b_0})\Lambda+\Lambda(\partial_t+\cL_{b_0})\varphi+\Lambda(a\nabla\log\Lambda)\cdot\nabla\varphi$ then gives
$(\partial_t+\cL_{b_0}-\sum_k\beta_kV_k-U)(\Lambda\varphi)=\Lambda(\partial_t+\cL_{\bar b}-V_{\bb}-U)\varphi$, so $\varphi=H_{\bb}/\Lambda$ solves Eq.~\eqref{eq:backward} with terminal value $g$. Uniqueness in the class where the representation~\eqref{eq:h-def} holds identifies $\varphi$ with $h$.
Corollary~\ref{cor:orth}: $h\equiv1$ solves Eq.~\eqref{eq:backward} when $V\equiv0$ and $g\equiv1$. Corollary~\ref{cor:boundary}: if $V_{\bb}\dd t=-\dd F$ pathwise, $e^{-\int_t^TV_{\bb}\dd s}=e^{F(T,X_T)-F(t,x)}$ inside the representation. Corollary~\ref{cor:disagree}: $V\ge0$ in the representation. In a network with nodal droop gains $k_i$, nodal noise $\sigma_i$ and a line-stress expert $u_{2}=-k_F\nabla_\delta C_F$, the multi-machine version of a droop--line-stress pair, $-V_{(1,1)}\dd t=k_F\sum_i(k_i/\sigma_i^2)\partial_{\delta_i}C_F\,\dd\delta_i$ is an exact one-form in the angles if and only if $(k_i/\sigma_i^2-k_j/\sigma_j^2)\partial_{\delta_i}\partial_{\delta_j}C_F=0$ for $i\ne j$, and $\partial_{\delta_i}\partial_{\delta_j}C_F\ne0$ precisely across monitored lines.

\paragraph{Mixtures, Eq.~\eqref{eq:or}.} The density process of $\sum_\ell w_\ell\Pp_\ell$ is $\Lambda_t=\sum_\ell w_\ell\ell_\ell(t)$, and $\dd\Lambda_t=\Lambda_t(\sum_\ell\pi_\ell\theta_\ell)^\top\dd W_t$ with $\pi_\ell=w_\ell\ell_\ell/\Lambda_t$. Girsanov's theorem gives the drift. For Doob experts with a common potential, $\ell_\ell(t)=e^{-\int_0^tV}h_\ell(t,X_t)/h_\ell(0,x_0)$ and the common factor cancels in $\pi_\ell$.

\paragraph{Residual weight, Eq.~\eqref{eq:residual}.} With $v=\sigma^\top\nabla\log\widehat h$, $\dd\Q_{\bar b}/\dd\widehat\Q=\exp[-\int v^\top\dd\widehat W-\frac12\int\norm v^2\dd t]$. It\^o's formula for $\log\widehat h(t,X_t)$ under $\widehat\Q$ gives $\int_0^Tv^\top\dd\widehat W=\log[\widehat h(T,X_T)/\widehat h(0,x_0)]-\int_0^T[\widehat h^{-1}(\partial_t+\cL_{\bar b})\widehat h+\frac12\norm v^2]\dd t$; inserting this in Eq.~\eqref{eq:mainfactor} gives the result.

\paragraph{Exponential family and H\"older bound.} Equation~\eqref{eq:expfam} follows by differentiating $Z_{\bb}=\E_\R[C\,e^{\sum_k\beta_k\log\ell_k}]$ in the interior of the admissible set. For $\beta_k\ge0$, $\sum_k\beta_k\le1$, the generalized H\"older inequality with exponents $1/\beta_k$, completed by the constant function, gives $\E_\R\prod_k\ell_k^{\beta_k}\le\prod_k(\E_\R\ell_k)^{\beta_k}=1$. The reuse estimate follows from a second-order expansion of $\log\E_{\Pp^\star_{\bb}}[e^{2\Delta\bb\cdot\log\bm\ell}]-2\log\E_{\Pp^\star_{\bb}}[e^{\Delta\bb\cdot\log\bm\ell}]$.

\paragraph{First cumulant in the Gaussian example.} Under $\Q_{\bar b}$, $X_s-a=(X_t-a)\,u(s)^2/u(t)^2+$ (zero-mean noise independent of $X_t$), with $u(s)=s_0^2+\varepsilon(T-s)$. Hence $\partial_x\E^{t,x}[-\int_t^TV\dd s]=2\varepsilon(x-a)u(t)^{-4}\int_t^Tu(s)^2\dd s=\frac{2(x-a)}{3u(t)^4}(u(t)^3-s_0^6)$, and the guided drift is $\bar b+\varepsilon$ times this.

\paragraph{Telescoping, Eq.~\eqref{eq:telescope}.} At leading order $\Phi_k$ solves $\partial_t\Phi_k+b_0\cdot\nabla\Phi_k-\frac12\nabla\Phi_k^\top a_0\nabla\Phi_k+\varepsilon V_k=0$. Expanding the square in Eq.~\eqref{eq:action} gives $\cS_{\bb}=\cS_0+\sum_k\beta_k\int_0^T[(\dot x-b_0)\cdot\nabla\Phi_k+\frac12\nabla\Phi_k^\top a_0\nabla\Phi_k]\dd t$, and the Hamilton--Jacobi equation turns the integrand into $\frac{\dd}{\dd t}\Phi_k(t,x_t)+\varepsilon V_k$. Across a kink the tangential derivative of $\Phi_k$ is continuous and the equation holds on each side, so the identity survives for paths along a switching surface.

\section{Early-steering floor and sibling geometry}\label{app:floor}

\paragraph{When is steering too late?}\label{sec:floor}
Suppose a sampler follows some prefix dynamics up to time $t$ (the reference, or the nominal process) and only then applies guidance. With $\Psi$ the full weight and $M_t=\E[\Psi\mid\cF_t]$ its conditional expectation, every such sampler has
\begin{equation}\label{eq:floor}
\CV^2\ \ge\ F(t):=\frac{\E[M_t^2]}{Z^2}-1
\end{equation}
(proof below). The floor is a $\chi^2$ divergence between the prefix laws of the target and of the prefix dynamics; it is non-decreasing, $F(0)=0$, and $F(T)$ is the $\CV^2$ of the unguided sampler. Since the order-two R\'enyi divergence dominates the Kullback--Leibler divergence~\citep{vanerven2014},
\begin{equation}\label{eq:energy}
\log\big(1+F(t)\big)\ \ge\ \frac12\,\E_{\Pp^\star}\!\int_0^t\norm{\theta^\star_s}^2\dd s,
\end{equation}
where $\sigma\theta^\star$ is the optimal steering relative to the prefix dynamics (for the nominal prefix, $\theta^\star=\sigma^\top\nabla\log h$): steering is too late once the optimal process has spent more than $O(1)$ nats of control. The numerator $\E[M_t^2]$ is the joint weight of two \emph{sibling} paths that share the prefix and then evolve independently; in weak noise it is governed by a Y-shaped saddle whose trunk is paid once and whose branches are paid twice. Closely related second moments govern multilevel splitting~\citep{dean2009}.

\noindent \emph{Proof.} Let $\Psi\ge0$ be square-integrable under the prefix dynamics $\Q$, $Z=\E_\Q\Psi>0$. A proposal that leaves the law of $X_{[0,t]}$ equal to $\Q$ may choose any absolutely continuous conditional law for the future; its weight $W=\Psi\,\dd\Q/\dd\widehat\Q$ satisfies $\E_{\widehat\Q}[W\mid\cF_t]=M_t:=\E_\Q[\Psi\mid\cF_t]$, and Jensen's inequality gives $\E_{\widehat\Q}W^2\ge\E_\Q M_t^2$, which is Eq.~\eqref{eq:floor}. Equality holds for the optimal conditional future. Since $\dd\Pp^\star/\dd\Q|_{\cF_t}=M_t/Z$, $F(t)$ is the $\chi^2$ divergence of the prefix laws; it is non-decreasing because $M_t^2$ is a submartingale. For fixed $x_0$ the prefix law of $\Pp^\star$ is that of the Doob process on $[0,t]$, and Girsanov's theorem gives the relative entropy in Eq.~\eqref{eq:energy}; the inequality is the monotonicity of R\'enyi divergences in their order. If $X^{(1)},X^{(2)}$ share a $\Q$-prefix through $t$ and have independent $\Q$-futures given it, $\E_\Q M_t^2=\E[\Psi(X^{(1)})\Psi(X^{(2)})]$. In weak noise this second moment is dominated by a Y-shaped saddle: the trunk's reference action counted once, its reweighting and both branches counted twice. The branch point is the externally chosen onset $t$; varying $t$ gives a family of Y problems, and the Y saddle can differ from a pair of ordinary instantons.

\section{Numerical methods and parameters}\label{app:numerics}
\paragraph{Common elements.} SDEs: Euler--Maruyama with exact Euler-kernel log-likelihood ratios accumulated on the realized increments. Weights are handled in the log domain; $\CV^2$ and $\ESS/N=(\sum w)^2/(N\sum w^2)$ are computed from normalized weights. Oracles: Crank--Nicolson for the backward equation with second-order central differences (grid P\'eclet numbers below two), Dirichlet or reflecting boundaries as stated, sparse LU factorization of the time-independent operator. Doob guidance from an oracle uses bilinear interpolation of $\nabla\log h$ at stored time levels. Instantons: direct minimization of the discretized action (with the terminal preference as a soft constraint where stated) by L-BFGS with gradients from automatic differentiation (JAX), from physically motivated initial guesses, one per route.

\paragraph{E0.} $\varepsilon=T=1$, $s_0=0.3$, $a=2.5$, $\mu\in[0,1.5]$; 400 time steps on a grid geometric in $u=s_0^2+\varepsilon\tau$; $2\times10^4$ paths per proposal; PDE: 801 points on $[a-4,a+4]$, 4000 steps.

\paragraph{E1 (ligand and receptor).} Parameters as in Sec.~\ref{sec:emol}; grid spacing $0.02$ ($0.04$ and $0.01$ for the convergence check of the factorization), reflecting boundaries (ghost nodes), $1500$ Crank--Nicolson steps; $4000$ paths per proposal with $\Delta t=10^{-3}$ and reflection at the walls. Instantons: 300 nodes, $J=\int[(\dot s-b_s)^2/4D_s+(\dot q-b_q)^2/4D_q]\dd t-\log g_1g_2(x_T)$.

\paragraph{E2 (cylinder).} F\"oppl equilibrium for $x_v=1.8$ ($y_v=0.709$, $|\Gamma|=8.27$), core radius $0.6$; camera centers at $1.15\times$ the separation points and at the vortex centers, partition $\chi_A=\mathrm{sigmoid}[(d_B^2-d_A^2)/0.35]$; disagreement profile of width $0.3$ at the midpoint between the upper cameras. $\Delta t=0.01$, $N=800$, Heun-predictor drift in the Gaussian kernel, reflection at $r=1$. Oracle: polar grid in $\log r$ and the polar angle, $r\le7$ with absorbing outer boundary, $150\times480$ nodes ($214\times640$ at $s=0.45$), central differences with upwinding where the cell P\'eclet number exceeds two, Crank--Nicolson with a Rannacher start, $2400$ steps. Instantons: minimum-action paths in path space (the noise is invertible), L-BFGS with automatic differentiation, waypoint initial guesses, one per route. Gaussian tubes in continuous time with the multiplicative-noise terms, Laplace-consistent ordering (the $O(1)$ term $\frac12\nabla\mathrm{tr}(aA)$ kept only in the $c$ equation). $4\times10^4$ paths per sampler.

\paragraph{E3 (nine-bus).} Anderson--Fouad data~\citep{anderson2003} on a 100\,MVA base: $H=(23.64,6.40,3.01)$\,s, $M_i=2H_i/\omega_s$, $x'_d=(0.0608,0.1198,0.1813)$, GSU reactances $(0.0576,0.0625,0.0586)$, line reactances as published, lossless, $E=1.05$; dispatch $P_2=1.55$, $P_3=1.05$, G1 slack; loads $1.25$, $0.90$, $1.00$ at buses 5, 6, 8; droop $k_i=S_i/(0.05\,\omega_s)$ with $S=(247.5,192,128)$\,MVA and mechanical damping $0.2k_i$; $D^L_j=0.1$; noise $\sigma_g=0.03$ on each generator and Ornstein--Uhlenbeck load drivers $\sigma_j=(0.14,0.14,1.1)$, $\tau_c=0.25$\,s; burst $1.5$ at bus 8; relay $\tau=0.15$\,s with softplus width $0.05$; trip indicators $-\frac12[(1-H_i)_+/0.05]^2$. Experts: $\Delta k=0.1$ at G2, limiter gain $k_F=0.01$ with wall at $0.95F^{\rm rate}$, width $0.1$. $T=2$\,s, $N=1000$ steps; Heun-predictor drift inside the Gaussian Euler kernel (so all weights remain exact). Instantons: L-BFGS in noise space ($6000$ variables) from three initial guesses per transformer ($17$ per route in the multi-start check at $s=1$). Gaussian tubes: Eq.~\eqref{eq:riccati}. Adaptive dressing: $2\times10^4$ paths per round, affine feedback pooled over windows of $25$ steps, ridge $0.1$ on standardized features, damping $\frac12$ between rounds.

\section{Replications}\label{app:replications}
\begin{figure}[htbp]\centering
\includegraphics[width=0.95\linewidth]{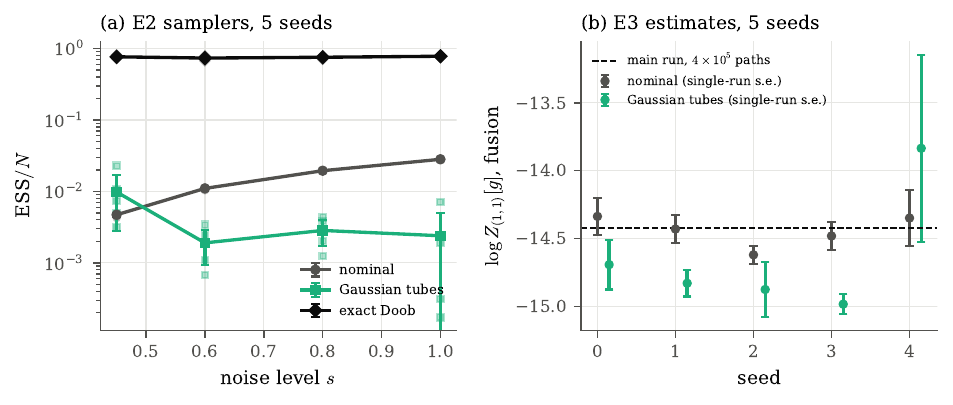}
\caption{\textbf{Replications.} (a) $\ESS/N$ of three samplers in E2 for five seeds (points) with mean and standard deviation. (b) E3 estimates of $\log Z_{(1,1)}[g]$, i.e.\ $\log P(\text{trip})$ under the fused law plus $\log Z_{(1,1)}[1]=-7.18$, for five seeds, with single-run standard errors, and the main brute-force run (dashed).}\label{fig:replications}
\end{figure}

Instanton actions, Gaussian tubes, Laplace estimates and the oracle are deterministic and were checked for convergence separately. Their numerical errors are discretization errors, not sampling errors, so they need no replication. What does need replication are effective sample sizes, comparisons between samplers, and estimates whose effective sample size is small; for heavy-tailed weights the single-run standard error is itself unreliable. We therefore repeated every sampler comparison of E2 and E3 with five independent seeds, reusing the deterministic ingredients (Table~\ref{tab:replications}, Fig.~\ref{fig:replications}). The conclusions drawn in the main text are those that survive replication. Exact Doob guidance and brute-force estimates are reproducible to their stated errors. Tube-guided estimates are unbiased, but in finite runs they are systematically low; their ESS fluctuates by a factor of two to ten between seeds and is not a reliable figure of merit on its own.

\begin{table}[htbp]\centering\small
\begin{tabular}{@{}lllll@{}}\toprule
 & sampler & $\ESS/N$ (mean $\pm$ SD) & $\log Z$ (mean $\pm$ SD) & exact $\log Z$\\\midrule
E2, $s=1$ & nominal & $0.028\pm0.001$ & $-4.04\pm0.02$ & $-4.03$\\
 & tubes & $0.002\pm0.003$ & $-3.96\pm0.26$ & \\
 & Doob & $0.78\pm0.01$ & $-4.032\pm0.003$ & \\
\addlinespace[2pt]
E2, $s=0.8$ & nominal & $0.019\pm0.000$ & $-4.49\pm0.01$ & $-4.46$\\
 & tubes & $0.003\pm0.001$ & $-4.64\pm0.05$ & \\
 & Doob & $0.75\pm0.03$ & $-4.460\pm0.004$ & \\
\addlinespace[2pt]
E2, $s=0.6$ & nominal & $0.011\pm0.000$ & $-5.28\pm0.05$ & $-5.31$\\
 & tubes & $0.002\pm0.001$ & $-5.47\pm0.11$ & \\
 & Doob & $0.74\pm0.04$ & $-5.305\pm0.004$ & \\
\addlinespace[2pt]
E2, $s=0.45$ & nominal & $0.005\pm0.000$ & $-6.59\pm0.10$ & $-6.55$\\
 & tubes & $0.010\pm0.007$ & $-6.79\pm0.04$ & \\
 & Doob & $0.77\pm0.03$ & $-6.554\pm0.001$ & \\
\addlinespace[2pt]
E3, fusion & nominal & $(1.0\pm0.7)\times10^{-3}$ & $-14.44\pm0.10$ & $-14.42\pm0.10^\ast$\\
 & tubes & $(1.7\pm1.7)\times10^{-3}$ & $-14.64\pm0.41$ & \\
 & SMC & $0.18\pm0.03$ (final) & $-14.47\pm0.17$ & \\
\bottomrule\end{tabular}
\caption{\textbf{Five-seed replications.} Paths per run: $4\times10^4$ in E2; $10^5$ nominal and $4\times10^4$ tube-guided in E3. The exact value is Doob-guided importance sampling (E2) or, marked $^\ast$, the $4\times10^5$-path brute-force run (E3). SMC: guided and twisted sequential Monte Carlo, $4\times10^4$ particles (Sec.~\ref{sec:egrid}).}\label{tab:replications}
\end{table}

\section{Technical issues and extensibility}\label{app:limits}
\begin{enumerate}[label=\arabic*.]
\item \textbf{Soft feasibility and support.} Strictly positive factors avoid exact exclusion of trajectories; very small factors still cause numerical degeneracy, so defensive mixture components and log-domain weights are essential.
\item \textbf{Common covariance.} Different diffusion matrices give mutually singular path laws; discrete-time products are legitimate as discretized targets but need their own convergence study. In inertial models experts may change only the drifts of the noisy (velocity) coordinates.
\item \textbf{Jumps.} Hybrid gates, line switching or phase changes add jump-rate likelihood factors with common jump support and compensators; the diffusion formulas do not apply as such.
\item \textbf{Semantics.} Unrelated predictors do not become independent evidence because their path probabilities can be multiplied. Fusion requires a shared reference and distinct justified factors; consensus is weaker but meaningful.
\item \textbf{Clock and Markov closure.} All three examples use physical time; history-dependent variables may require state augmentation, and an SDE in an insufficient collective variable is an approximation.
\item \textbf{Integrability.} Fusion and over-tempering ($\sum_k\beta_k>1$) can make $Z_{\bb}$ infinite or dominated by rare trajectories when an implied objective is unbounded, as droop is once synchronism is lost.
\end{enumerate}

\renewcommand{\bibfont}{\small}


\begin{thebibliography}{100}
\providecommand{\natexlab}[1]{#1}
\providecommand{\url}[1]{\texttt{#1}}
\expandafter\ifx\csname urlstyle\endcsname\relax
  \providecommand{\doi}[1]{doi: #1}\else
  \providecommand{\doi}{doi: \begingroup \urlstyle{rm}\Url}\fi

\bibitem[Dror et~al.(2012)Dror, Dirks, Grossman, Xu, and Shaw]{dror2012}
Ron~O. Dror, Robert~M. Dirks, J.~P. Grossman, Huafeng Xu, and David~E. Shaw.
\newblock Biomolecular simulation: A computational microscope for molecular biology.
\newblock \emph{Annual Review of Biophysics}, 41:\penalty0 429--452, 2012.
\newblock \doi{10.1146/annurev-biophys-042910-155245}.

\bibitem[Bruce et~al.(2018)Bruce, Ganotra, Kokh, Sadiq, and Wade]{bruce2018}
Neil~J. Bruce, Gaurav~K. Ganotra, Daria~B. Kokh, S.~Kashif Sadiq, and Rebecca~C. Wade.
\newblock New approaches for computing ligand--receptor binding kinetics.
\newblock \emph{Current Opinion in Structural Biology}, 49:\penalty0 1--10, 2018.
\newblock \doi{10.1016/j.sbi.2017.10.001}.

\bibitem[Leimkuhler and Matthews(2015)]{leimkuhler2015}
Ben Leimkuhler and Charles Matthews.
\newblock \emph{Molecular Dynamics: With Deterministic and Stochastic Numerical Methods}, volume~39 of \emph{Interdisciplinary Applied Mathematics}.
\newblock Springer, Cham, 2015.
\newblock \doi{10.1007/978-3-319-16375-8}.

\bibitem[Ouellette et~al.(2006)Ouellette, Xu, and Bodenschatz]{ouellette2006}
Nicholas~T. Ouellette, Haitao Xu, and Eberhard Bodenschatz.
\newblock A quantitative study of three-dimensional {L}agrangian particle tracking algorithms.
\newblock \emph{Experiments in Fluids}, 40\penalty0 (2):\penalty0 301--313, 2006.
\newblock \doi{10.1007/s00348-005-0068-7}.

\bibitem[Chertkov et~al.(2010)Chertkov, Kroc, Krzakala, Vergassola, and Zdeborov{\'a}]{chertkov2010}
Michael Chertkov, Lukas Kroc, Florent Krzakala, Massimo Vergassola, and Lenka Zdeborov{\'a}.
\newblock Inference in particle tracking experiments by passing messages between images.
\newblock \emph{Proceedings of the National Academy of Sciences}, 107\penalty0 (17):\penalty0 7663--7668, 2010.
\newblock \doi{10.1073/pnas.0910994107}.

\bibitem[Kundur(1994)]{kundur1994}
Prabha Kundur.
\newblock \emph{Power System Stability and Control}.
\newblock McGraw-Hill, New York, 1994.

\bibitem[Machowski et~al.(2008)Machowski, Bialek, and Bumby]{machowski2008}
Jan Machowski, Janusz~W. Bialek, and James~R. Bumby.
\newblock \emph{Power System Dynamics: Stability and Control}.
\newblock Wiley, Chichester, 2nd edition, 2008.

\bibitem[Copeland et~al.(2006)Copeland, Pompliano, and Meek]{copeland2006}
Robert~A. Copeland, David~L. Pompliano, and Thomas~D. Meek.
\newblock Drug--target residence time and its implications for lead optimization.
\newblock \emph{Nature Reviews Drug Discovery}, 5\penalty0 (9):\penalty0 730--739, 2006.
\newblock \doi{10.1038/nrd2082}.

\bibitem[Wolf et~al.(2020)Wolf, Lickert, Bray, and Stock]{wolf2020}
Steffen Wolf, Benjamin Lickert, Simon Bray, and Gerhard Stock.
\newblock Multisecond ligand dissociation dynamics from atomistic simulations.
\newblock \emph{Nature Communications}, 11:\penalty0 2918, 2020.
\newblock \doi{10.1038/s41467-020-16655-1}.

\bibitem[Haller(2015)]{haller2015}
George Haller.
\newblock Lagrangian coherent structures.
\newblock \emph{Annual Review of Fluid Mechanics}, 47:\penalty0 137--162, 2015.
\newblock \doi{10.1146/annurev-fluid-010313-141322}.

\bibitem[Chertkov(2026{\natexlab{a}})]{chertkov2026gigawatts}
Michael Chertkov.
\newblock When gigawatts of computational load disappear: Cycle-space certificates for grid synchronization and transient stability.
\newblock arXiv:2609.27989, 2026{\natexlab{a}}.
\newblock URL \url{https://arxiv.org/abs/2609.27989}.

\bibitem[Chertkov(2026{\natexlab{b}})]{chertkov2026completion}
Michael Chertkov.
\newblock How suboptimal is my stochastic network controller allowed to be? {C}ompletion certificates with application to power grids hosting {AI} data centers.
\newblock arXiv:2610.03275, 2026{\natexlab{b}}.
\newblock URL \url{https://arxiv.org/abs/2610.03275}.

\bibitem[Hinton(2002)]{hinton2002}
Geoffrey~E. Hinton.
\newblock Training products of experts by minimizing contrastive divergence.
\newblock \emph{Neural Computation}, 14\penalty0 (8):\penalty0 1771--1800, 2002.
\newblock \doi{10.1162/089976602760128018}.

\bibitem[Du et~al.(2023)Du, Durkan, Strudel, Tenenbaum, Dieleman, Fergus, Sohl-Dickstein, Doucet, and Grathwohl]{du2023}
Yilun Du, Conor Durkan, Robin Strudel, Joshua~B. Tenenbaum, Sander Dieleman, Rob Fergus, Jascha Sohl-Dickstein, Arnaud Doucet, and Will Grathwohl.
\newblock Reduce, reuse, recycle: Compositional generation with energy-based diffusion models and {MCMC}.
\newblock In \emph{Proceedings of the 40th International Conference on Machine Learning}, volume 202 of \emph{Proceedings of Machine Learning Research}, pages 8489--8510, 2023.
\newblock URL \url{https://proceedings.mlr.press/v202/du23a.html}.

\bibitem[Skreta et~al.(2025{\natexlab{a}})Skreta, Akhound-Sadegh, Ohanesian, Bondesan, Aspuru-Guzik, Doucet, Brekelmans, Tong, and Neklyudov]{skreta2025}
Marta Skreta, Tara Akhound-Sadegh, Viktor Ohanesian, Roberto Bondesan, Al{\'a}n Aspuru-Guzik, Arnaud Doucet, Rob Brekelmans, Alexander Tong, and Kirill Neklyudov.
\newblock {F}eynman--{K}ac correctors in diffusion: Annealing, guidance, and product of experts.
\newblock In \emph{Proceedings of the 42nd International Conference on Machine Learning}, volume 267 of \emph{Proceedings of Machine Learning Research}, pages 55906--55949, 2025{\natexlab{a}}.
\newblock URL \url{https://proceedings.mlr.press/v267/skreta25a.html}.

\bibitem[Skreta et~al.(2025{\natexlab{b}})Skreta, Atanackovic, Bose, Tong, and Neklyudov]{skreta2025superdiff}
Marta Skreta, Lazar Atanackovic, Avishek~Joey Bose, Alexander Tong, and Kirill Neklyudov.
\newblock The superposition of diffusion models using the {I}t{\^o} density estimator.
\newblock In \emph{International Conference on Learning Representations (ICLR)}, 2025{\natexlab{b}}.
\newblock URL \url{https://arxiv.org/abs/2412.17762}.

\bibitem[He et~al.(2026)He, Hern{\'a}ndez-Lobato, Du, and Vargas]{he2026rne}
Jiajun He, Jos{\'e}~Miguel Hern{\'a}ndez-Lobato, Yuanqi Du, and Francisco Vargas.
\newblock {RNE}: Plug-and-play diffusion inference-time control and energy-based training.
\newblock In \emph{International Conference on Learning Representations (ICLR)}, 2026.
\newblock URL \url{https://arxiv.org/abs/2506.05668}.

\bibitem[Monod et~al.(1965)Monod, Wyman, and Changeux]{monod1965}
Jacques Monod, Jeffries Wyman, and Jean-Pierre Changeux.
\newblock On the nature of allosteric transitions: A plausible model.
\newblock \emph{Journal of Molecular Biology}, 12\penalty0 (1):\penalty0 88--118, 1965.
\newblock \doi{10.1016/S0022-2836(65)80285-6}.

\bibitem[Boehr et~al.(2009)Boehr, Nussinov, and Wright]{boehr2009}
David~D. Boehr, Ruth Nussinov, and Peter~E. Wright.
\newblock The role of dynamic conformational ensembles in biomolecular recognition.
\newblock \emph{Nature Chemical Biology}, 5\penalty0 (11):\penalty0 789--796, 2009.
\newblock \doi{10.1038/nchembio.232}.

\bibitem[Taneda(1956)]{taneda1956}
Sadatoshi Taneda.
\newblock Experimental investigation of the wakes behind cylinders and plates at low {R}eynolds numbers.
\newblock \emph{Journal of the Physical Society of Japan}, 11\penalty0 (3):\penalty0 302--307, 1956.
\newblock \doi{10.1143/JPSJ.11.302}.

\bibitem[Coutanceau and Bouard(1977)]{coutanceau1977}
Madeleine Coutanceau and Roger Bouard.
\newblock Experimental determination of the main features of the viscous flow in the wake of a circular cylinder in uniform translation. {P}art 1. {S}teady flow.
\newblock \emph{Journal of Fluid Mechanics}, 79\penalty0 (2):\penalty0 231--256, 1977.
\newblock \doi{10.1017/S0022112077000135}.

\bibitem[Freidlin and Wentzell(2012)]{freidlin2012}
Mark~I. Freidlin and Alexander~D. Wentzell.
\newblock \emph{Random Perturbations of Dynamical Systems}.
\newblock Springer, Berlin, 3rd edition, 2012.
\newblock \doi{10.1007/978-3-642-25847-3}.

\bibitem[Adrian(2005)]{adrian2005}
Ronald~J. Adrian.
\newblock Twenty years of particle image velocimetry.
\newblock \emph{Experiments in Fluids}, 39\penalty0 (2):\penalty0 159--169, 2005.
\newblock \doi{10.1007/s00348-005-0991-7}.

\bibitem[Anderson and Fouad(2003)]{anderson2003}
P.~M. Anderson and A.~A. Fouad.
\newblock \emph{Power System Control and Stability}.
\newblock Wiley-IEEE Press, Piscataway, NJ, 2nd edition, 2003.

\bibitem[Sauer and Pai(1998)]{sauer1998}
Peter~W. Sauer and M.~A. Pai.
\newblock \emph{Power System Dynamics and Stability}.
\newblock Prentice Hall, Upper Saddle River, NJ, 1998.
\newblock ISBN 0-13-678830-0.

\bibitem[Choukse et~al.(2025)Choukse, Warrier, Heath, et~al.]{choukse2025}
Esha Choukse, Brijesh Warrier, Scot Heath, et~al.
\newblock Power stabilization for {AI} training datacenters.
\newblock arXiv:2508.14318, 2025.
\newblock URL \url{https://arxiv.org/abs/2508.14318}.

\bibitem[Ko and Zhu(2026)]{ko2026}
Min-Seung Ko and Hao Zhu.
\newblock Wide-area power system oscillations from large-scale {AI} workloads.
\newblock \emph{IEEE Transactions on Power Systems}, 41\penalty0 (5):\penalty0 3908--3921, 2026.
\newblock \doi{10.1109/TPWRS.2026.3685506}.

\bibitem[{\O}ksendal(2003)]{oksendal2003}
Bernt {\O}ksendal.
\newblock \emph{Stochastic Differential Equations: An Introduction with Applications}.
\newblock Springer, Berlin, 6th edition, 2003.
\newblock \doi{10.1007/978-3-642-14394-6}.

\bibitem[Del~Moral(2004)]{delmoral2004}
Pierre Del~Moral.
\newblock \emph{Feynman--{K}ac Formulae: Genealogical and Interacting Particle Systems with Applications}.
\newblock Springer, New York, 2004.
\newblock \doi{10.1007/978-1-4684-9393-1}.

\bibitem[Doob(1957)]{doob1957}
J.~L. Doob.
\newblock Conditional {B}rownian motion and the boundary limits of harmonic functions.
\newblock \emph{Bulletin de la Soci{\'e}t{\'e} Math{\'e}matique de France}, 85:\penalty0 431--458, 1957.
\newblock \doi{10.24033/bsmf.1494}.

\bibitem[Chetrite and Touchette(2015)]{chetrite2015}
Rapha{\"e}l Chetrite and Hugo Touchette.
\newblock Nonequilibrium {M}arkov processes conditioned on large deviations.
\newblock \emph{Annales Henri Poincar{\'e}}, 16\penalty0 (9):\penalty0 2005--2057, 2015.
\newblock \doi{10.1007/s00023-014-0375-8}.

\bibitem[Kappen(2005)]{kappen2005}
Hilbert~J. Kappen.
\newblock Linear theory for control of nonlinear stochastic systems.
\newblock \emph{Physical Review Letters}, 95\penalty0 (20):\penalty0 200201, 2005.
\newblock \doi{10.1103/PhysRevLett.95.200201}.

\bibitem[Todorov(2009)]{todorov2009}
Emanuel Todorov.
\newblock Compositionality of optimal control laws.
\newblock In \emph{Advances in Neural Information Processing Systems 22 (NIPS 2009)}, pages 1856--1864, 2009.

\bibitem[Grafke and Vanden-Eijnden(2019)]{grafke2019}
Tobias Grafke and Eric Vanden-Eijnden.
\newblock Numerical computation of rare events via large deviation theory.
\newblock \emph{Chaos}, 29\penalty0 (6):\penalty0 063118, 2019.
\newblock \doi{10.1063/1.5084025}.

\bibitem[Grafke et~al.(2015)Grafke, Grauer, and Sch{\"a}fer]{grafke2015}
Tobias Grafke, Rainer Grauer, and Tobias Sch{\"a}fer.
\newblock The instanton method and its numerical implementation in fluid mechanics.
\newblock \emph{Journal of Physics A: Mathematical and Theoretical}, 48\penalty0 (33):\penalty0 333001, 2015.
\newblock \doi{10.1088/1751-8113/48/33/333001}.

\bibitem[Grafke et~al.(2024)Grafke, Sch{\"a}fer, and Vanden-Eijnden]{grafke2024}
Tobias Grafke, Tobias Sch{\"a}fer, and Eric Vanden-Eijnden.
\newblock Sharp asymptotic estimates for expectations, probabilities, and mean first passage times in stochastic systems with small noise.
\newblock \emph{Communications on Pure and Applied Mathematics}, 77\penalty0 (4):\penalty0 2268--2330, 2024.
\newblock \doi{10.1002/cpa.22177}.

\bibitem[Glasserman and Wang(1997)]{glasserman1997}
Paul Glasserman and Yashan Wang.
\newblock Counterexamples in importance sampling for large deviations probabilities.
\newblock \emph{The Annals of Applied Probability}, 7\penalty0 (3):\penalty0 731--746, 1997.
\newblock \doi{10.1214/aoap/1034801251}.

\bibitem[Dupuis and Wang(2007)]{dupuis2007}
Paul Dupuis and Hui Wang.
\newblock Subsolutions of an {I}saacs equation and efficient schemes for importance sampling.
\newblock \emph{Mathematics of Operations Research}, 32\penalty0 (3):\penalty0 723--757, 2007.
\newblock \doi{10.1287/moor.1070.0266}.

\bibitem[Vanden-Eijnden and Weare(2012)]{vandeneijnden2012}
Eric Vanden-Eijnden and Jonathan Weare.
\newblock Rare event simulation of small noise diffusions.
\newblock \emph{Communications on Pure and Applied Mathematics}, 65\penalty0 (12):\penalty0 1770--1803, 2012.
\newblock \doi{10.1002/cpa.21428}.

\bibitem[Falkovich et~al.(1996)Falkovich, Kolokolov, Lebedev, and Migdal]{falkovich1996}
G.~Falkovich, I.~Kolokolov, V.~Lebedev, and A.~Migdal.
\newblock Instantons and intermittency.
\newblock \emph{Physical Review E}, 54\penalty0 (5):\penalty0 4896--4907, 1996.
\newblock \doi{10.1103/PhysRevE.54.4896}.

\bibitem[Chertkov(1997)]{chertkov1997}
Michael Chertkov.
\newblock Instanton for random advection.
\newblock \emph{Physical Review E}, 55\penalty0 (3):\penalty0 2722--2735, 1997.
\newblock \doi{10.1103/PhysRevE.55.2722}.

\bibitem[Genest and Zidek(1986)]{genest1986}
Christian Genest and James~V. Zidek.
\newblock Combining probability distributions: A critique and an annotated bibliography.
\newblock \emph{Statistical Science}, 1\penalty0 (1):\penalty0 114--135, 1986.
\newblock \doi{10.1214/ss/1177013825}.

\bibitem[Chertkov et~al.(2025)Chertkov, Behjoo, and Ahn]{chertkov2025sampling}
Michael Chertkov, Hamidreza Behjoo, and Sungsoo Ahn.
\newblock Sampling decisions: Exact path-space control for physics-informed generative sampling.
\newblock arXiv:2503.14549, 2025.
\newblock URL \url{https://arxiv.org/abs/2503.14549}.

\bibitem[Hartmann and Sch{\"u}tte(2012)]{hartmann2012}
Carsten Hartmann and Christof Sch{\"u}tte.
\newblock Efficient rare event simulation by optimal nonequilibrium forcing.
\newblock \emph{Journal of Statistical Mechanics: Theory and Experiment}, 2012\penalty0 (11):\penalty0 P11004, 2012.
\newblock \doi{10.1088/1742-5468/2012/11/P11004}.

\bibitem[N{\"u}sken and Richter(2021)]{nusken2021}
Nikolas N{\"u}sken and Lorenz Richter.
\newblock Solving high-dimensional {H}amilton--{J}acobi--{B}ellman {PDE}s using neural networks: Perspectives from the theory of controlled diffusions and measures on path space.
\newblock \emph{Partial Differential Equations and Applications}, 2\penalty0 (4):\penalty0 48, 2021.
\newblock \doi{10.1007/s42985-021-00102-x}.

\bibitem[Schorlepp et~al.(2021)Schorlepp, Grafke, and Grauer]{schorlepp2021}
Timo Schorlepp, Tobias Grafke, and Rainer Grauer.
\newblock {G}el'fand--{Y}aglom type equations for calculating fluctuations around instantons in stochastic systems.
\newblock \emph{Journal of Physics A: Mathematical and Theoretical}, 54\penalty0 (23):\penalty0 235003, 2021.
\newblock \doi{10.1088/1751-8121/abfb26}.

\bibitem[Bouchet and Reygner(2022)]{bouchet2022}
Freddy Bouchet and Julien Reygner.
\newblock Path integral derivation and numerical computation of large deviation prefactors for non-equilibrium dynamics through matrix {R}iccati equations.
\newblock \emph{Journal of Statistical Physics}, 189\penalty0 (2):\penalty0 21, 2022.
\newblock \doi{10.1007/s10955-022-02983-7}.

\bibitem[Ebener et~al.(2019)Ebener, Margazoglou, Friedrich, Biferale, and Grauer]{ebener2019}
Lasse Ebener, Georgios Margazoglou, Jan Friedrich, Luca Biferale, and Rainer Grauer.
\newblock Instanton based importance sampling for rare events in stochastic {PDE}s.
\newblock \emph{Chaos}, 29\penalty0 (6):\penalty0 063102, 2019.
\newblock \doi{10.1063/1.5085119}.

\bibitem[Rubinstein and Kroese(2004)]{rubinstein2004}
R.~Y. Rubinstein and D.~P. Kroese.
\newblock \emph{The Cross-Entropy Method: A Unified Approach to Combinatorial Optimization, {M}onte-{C}arlo Simulation and Machine Learning}.
\newblock Springer, New York, 2004.
\newblock \doi{10.1007/978-1-4757-4321-0}.

\bibitem[Zhang et~al.(2014)Zhang, Wang, Hartmann, Weber, and Sch{\"u}tte]{zhang2014}
W.~Zhang, H.~Wang, C.~Hartmann, M.~Weber, and C.~Sch{\"u}tte.
\newblock Applications of the cross-entropy method to importance sampling and optimal control of diffusions.
\newblock \emph{SIAM Journal on Scientific Computing}, 36\penalty0 (6):\penalty0 A2654--A2672, 2014.
\newblock \doi{10.1137/14096493X}.

\bibitem[Whiteley and Lee(2014)]{whiteley2014}
Nick Whiteley and Anthony Lee.
\newblock Twisted particle filters.
\newblock \emph{The Annals of Statistics}, 42\penalty0 (1):\penalty0 115--141, 2014.
\newblock \doi{10.1214/13-AOS1167}.

\bibitem[Guarniero et~al.(2017)Guarniero, Johansen, and Lee]{guarniero2017}
Pieralberto Guarniero, Adam~M. Johansen, and Anthony Lee.
\newblock The iterated auxiliary particle filter.
\newblock \emph{Journal of the American Statistical Association}, 112\penalty0 (520):\penalty0 1636--1647, 2017.
\newblock \doi{10.1080/01621459.2016.1222291}.

\bibitem[Heng et~al.(2020)Heng, Bishop, Deligiannidis, and Doucet]{heng2020}
Jeremy Heng, Adrian~N. Bishop, George Deligiannidis, and Arnaud Doucet.
\newblock Controlled sequential {Monte Carlo}.
\newblock \emph{The Annals of Statistics}, 48\penalty0 (5):\penalty0 2904--2929, 2020.
\newblock \doi{10.1214/19-AOS1914}.

\bibitem[Wolf and Stock(2018)]{wolf2018}
Steffen Wolf and Gerhard Stock.
\newblock Targeted molecular dynamics calculations of free energy profiles using a nonequilibrium friction correction.
\newblock \emph{Journal of Chemical Theory and Computation}, 14\penalty0 (12):\penalty0 6175--6182, 2018.
\newblock \doi{10.1021/acs.jctc.8b00835}.

\bibitem[Wolf et~al.(2023)Wolf, Post, and Stock]{wolf2023}
Steffen Wolf, Matthias Post, and Gerhard Stock.
\newblock Path separation of dissipation-corrected targeted molecular dynamics simulations of protein--ligand unbinding.
\newblock \emph{Journal of Chemical Physics}, 158\penalty0 (12):\penalty0 124106, 2023.
\newblock \doi{10.1063/5.0138761}.

\bibitem[Kramers(1940)]{kramers1940}
H.~A. Kramers.
\newblock Brownian motion in a field of force and the diffusion model of chemical reactions.
\newblock \emph{Physica}, 7\penalty0 (4):\penalty0 284--304, 1940.
\newblock \doi{10.1016/S0031-8914(40)90098-2}.

\bibitem[H{\"a}nggi et~al.(1990)H{\"a}nggi, Talkner, and Borkovec]{hanggi1990}
Peter H{\"a}nggi, Peter Talkner, and Michal Borkovec.
\newblock Reaction-rate theory: Fifty years after {K}ramers.
\newblock \emph{Reviews of Modern Physics}, 62\penalty0 (2):\penalty0 251--341, 1990.
\newblock \doi{10.1103/RevModPhys.62.251}.

\bibitem[Koshland(1958)]{koshland1958}
D.~E. Koshland, Jr.
\newblock Application of a theory of enzyme specificity to protein synthesis.
\newblock \emph{Proceedings of the National Academy of Sciences}, 44\penalty0 (2):\penalty0 98--104, 1958.
\newblock \doi{10.1073/pnas.44.2.98}.

\bibitem[Hammes et~al.(2009)Hammes, Chang, and Oas]{hammes2009}
Gordon~G. Hammes, Yu-Chu Chang, and Terrence~G. Oas.
\newblock Conformational selection or induced fit: A flux description of reaction mechanism.
\newblock \emph{Proceedings of the National Academy of Sciences}, 106\penalty0 (33):\penalty0 13737--13741, 2009.
\newblock \doi{10.1073/pnas.0907195106}.

\bibitem[Greives and Zhou(2014)]{greives2014}
Nicholas Greives and Huan-Xiang Zhou.
\newblock Both protein dynamics and ligand concentration can shift the binding mechanism between conformational selection and induced fit.
\newblock \emph{Proceedings of the National Academy of Sciences}, 111\penalty0 (28):\penalty0 10197--10202, 2014.
\newblock \doi{10.1073/pnas.1407545111}.

\bibitem[Vogt and Di~Cera(2012)]{vogt2012}
Austin~D. Vogt and Enrico Di~Cera.
\newblock Conformational selection or induced fit? {A} critical appraisal of the kinetic mechanism.
\newblock \emph{Biochemistry}, 51\penalty0 (30):\penalty0 5894--5902, 2012.
\newblock \doi{10.1021/bi3006913}.

\bibitem[Plattner and No{\'e}(2015)]{plattner2015}
Nuria Plattner and Frank No{\'e}.
\newblock Protein conformational plasticity and complex ligand-binding kinetics explored by atomistic simulations and {M}arkov models.
\newblock \emph{Nature Communications}, 6:\penalty0 7653, 2015.
\newblock \doi{10.1038/ncomms8653}.

\bibitem[Tiwary et~al.(2015)Tiwary, Limongelli, Salvalaglio, and Parrinello]{tiwary2015}
Pratyush Tiwary, Vittorio Limongelli, Matteo Salvalaglio, and Michele Parrinello.
\newblock Kinetics of protein--ligand unbinding: Predicting pathways, rates, and rate-limiting steps.
\newblock \emph{Proceedings of the National Academy of Sciences}, 112\penalty0 (5):\penalty0 E386--E391, 2015.
\newblock \doi{10.1073/pnas.1424461112}.

\bibitem[Teo et~al.(2016)Teo, Mayne, Schulten, and Leli{\`e}vre]{teo2016}
Ivan Teo, Christopher~G. Mayne, Klaus Schulten, and Tony Leli{\`e}vre.
\newblock Adaptive multilevel splitting method for molecular dynamics calculation of benzamidine--trypsin dissociation time.
\newblock \emph{Journal of Chemical Theory and Computation}, 12\penalty0 (6):\penalty0 2983--2989, 2016.
\newblock \doi{10.1021/acs.jctc.6b00277}.

\bibitem[F{\"o}ppl(1913)]{foppl1913}
L.~F{\"o}ppl.
\newblock Wirbelbewegung hinter einem {K}reiszylinder.
\newblock \emph{Sitzungsberichte der K{\"o}niglich Bayerischen Akademie der Wissenschaften, Mathematisch-physikalische Klasse}, pages 1--17, 1913.

\bibitem[Saffman(1992)]{saffman1992}
P.~G. Saffman.
\newblock \emph{Vortex Dynamics}.
\newblock Cambridge University Press, Cambridge, 1992.
\newblock \doi{10.1017/CBO9780511624063}.

\bibitem[Tang and Aubry(1997)]{tang1997}
Shaojie Tang and Nadine Aubry.
\newblock On the symmetry breaking instability leading to vortex shedding.
\newblock \emph{Physics of Fluids}, 9\penalty0 (9):\penalty0 2550--2561, 1997.
\newblock \doi{10.1063/1.869372}.

\bibitem[Protas(2004)]{protas2004}
Bartosz Protas.
\newblock Linear feedback stabilization of laminar vortex shedding based on a point vortex model.
\newblock \emph{Physics of Fluids}, 16\penalty0 (12):\penalty0 4473--4488, 2004.
\newblock \doi{10.1063/1.1808773}.

\bibitem[Williamson(1996)]{williamson1996}
C.~H.~K. Williamson.
\newblock Vortex dynamics in the cylinder wake.
\newblock \emph{Annual Review of Fluid Mechanics}, 28:\penalty0 477--539, 1996.
\newblock \doi{10.1146/annurev.fl.28.010196.002401}.

\bibitem[Jung et~al.(1993)Jung, T{\'e}l, and Ziemniak]{jung1993}
C.~Jung, T.~T{\'e}l, and E.~Ziemniak.
\newblock Application of scattering chaos to particle transport in a hydrodynamical flow.
\newblock \emph{Chaos}, 3\penalty0 (4):\penalty0 555--568, 1993.
\newblock \doi{10.1063/1.165960}.

\bibitem[Duan and Wiggins(1997)]{duan1997}
J.~Duan and S.~Wiggins.
\newblock Lagrangian transport and chaos in the near wake of the flow around an obstacle: A numerical implementation of lobe dynamics.
\newblock \emph{Nonlinear Processes in Geophysics}, 4\penalty0 (3):\penalty0 125--136, 1997.
\newblock \doi{10.5194/npg-4-125-1997}.

\bibitem[Haynes and Vanneste(2014)]{haynes2014}
P.~H. Haynes and J.~Vanneste.
\newblock Dispersion in the large-deviation regime. {P}art 1: Shear flows and periodic flows.
\newblock \emph{Journal of Fluid Mechanics}, 745:\penalty0 321--350, 2014.
\newblock \doi{10.1017/jfm.2014.64}.

\bibitem[Sciacchitano(2019)]{sciacchitano2019}
Andrea Sciacchitano.
\newblock Uncertainty quantification in particle image velocimetry.
\newblock \emph{Measurement Science and Technology}, 30\penalty0 (9):\penalty0 092001, 2019.
\newblock \doi{10.1088/1361-6501/ab1db8}.

\bibitem[Li et~al.(2024)Li, Biferale, Bonaccorso, Scarpolini, and Buzzicotti]{li2024}
Tianyi Li, Luca Biferale, Fabio Bonaccorso, Martino~Andrea Scarpolini, and Michele Buzzicotti.
\newblock Synthetic {L}agrangian turbulence by generative diffusion models.
\newblock \emph{Nature Machine Intelligence}, 6\penalty0 (4):\penalty0 393--403, 2024.
\newblock \doi{10.1038/s42256-024-00810-0}.

\bibitem[Chertkov(2026{\natexlab{c}})]{chertkov2026ellipsoid}
Michael Chertkov.
\newblock Lagrangian ellipsoid diagnostics in rough two-dimensional synthetic flows: Aspect-ratio saturation and reduced modeling.
\newblock \emph{Physics of Fluids}, 38\penalty0 (9):\penalty0 095138, 2026{\natexlab{c}}.
\newblock \doi{10.1063/5.0345858}.

\bibitem[Ettel et~al.(2026)Ettel, Samuel, Chertkov, and Schumacher]{ettel2026}
Matti Ettel, Roshan~J. Samuel, Michael Chertkov, and J{\"o}rg Schumacher.
\newblock Lagrangian single-particle, multi-particle and topological analyses in turbulent {R}ayleigh--{B}{\'e}nard convection.
\newblock arXiv:2605.22326, 2026.
\newblock URL \url{https://arxiv.org/abs/2605.22326}.

\bibitem[Bergen and Hill(1981)]{bergen1981}
A.~R. Bergen and D.~J. Hill.
\newblock A structure preserving model for power system stability analysis.
\newblock \emph{IEEE Transactions on Power Apparatus and Systems}, PAS-100\penalty0 (1):\penalty0 25--35, 1981.
\newblock \doi{10.1109/TPAS.1981.316883}.

\bibitem[D{\"o}rfler and Bullo(2012)]{dorfler2012}
Florian D{\"o}rfler and Francesco Bullo.
\newblock Synchronization and transient stability in power networks and nonuniform {K}uramoto oscillators.
\newblock \emph{SIAM Journal on Control and Optimization}, 50\penalty0 (3):\penalty0 1616--1642, 2012.
\newblock \doi{10.1137/110851584}.

\bibitem[IEE(2012)]{ieee2012}
\emph{{IEEE} Guide for Loading Mineral-Oil-Immersed Transformers and Step-Voltage Regulators}.
\newblock IEEE, New York, 2012.
\newblock URL \url{https://doi.org/10.1109/IEEESTD.2012.6166928}.
\newblock IEEE Std C57.91-2011.

\bibitem[Sch{\"a}fer et~al.(2018{\natexlab{a}})Sch{\"a}fer, Witthaut, Timme, and Latora]{schafer2018cascades}
Benjamin Sch{\"a}fer, Dirk Witthaut, Marc Timme, and Vito Latora.
\newblock Dynamically induced cascading failures in power grids.
\newblock \emph{Nature Communications}, 9:\penalty0 1975, 2018{\natexlab{a}}.
\newblock \doi{10.1038/s41467-018-04287-5}.

\bibitem[Singhal et~al.(2025)Singhal, Horvitz, Teehan, Ren, Yu, McKeown, and Ranganath]{singhal2025}
Raghav Singhal, Zachary Horvitz, Ryan Teehan, Mengye Ren, Zhou Yu, Kathleen McKeown, and Rajesh Ranganath.
\newblock A general framework for inference-time scaling and steering of diffusion models.
\newblock In \emph{Proceedings of the 42nd International Conference on Machine Learning}, volume 267 of \emph{Proceedings of Machine Learning Research}, pages 55810--55827, 2025.
\newblock URL \url{https://proceedings.mlr.press/v267/singhal25b.html}.

\bibitem[E et~al.(2004)E, Ren, and Vanden-Eijnden]{e2004}
Weinan E, Weiqing Ren, and Eric Vanden-Eijnden.
\newblock Minimum action method for the study of rare events.
\newblock \emph{Communications on Pure and Applied Mathematics}, 57\penalty0 (5):\penalty0 637--656, 2004.
\newblock \doi{10.1002/cpa.20005}.

\bibitem[Schorlepp et~al.(2023)Schorlepp, Tong, Grafke, and Stadler]{schorlepp2023}
Timo Schorlepp, Shanyin Tong, Tobias Grafke, and Georg Stadler.
\newblock Scalable methods for computing sharp extreme event probabilities in infinite-dimensional stochastic systems.
\newblock \emph{Statistics and Computing}, 33\penalty0 (6):\penalty0 137, 2023.
\newblock \doi{10.1007/s11222-023-10307-2}.

\bibitem[Tong et~al.(2023)Tong, Vanden-Eijnden, and Stadler]{tong2023}
Shanyin Tong, Eric Vanden-Eijnden, and Georg Stadler.
\newblock Estimating earthquake-induced tsunami height probabilities without sampling.
\newblock \emph{Pure and Applied Geophysics}, 180\penalty0 (5):\penalty0 1587--1597, 2023.
\newblock \doi{10.1007/s00024-023-03281-3}.

\bibitem[Chertkov et~al.(2011)Chertkov, Pan, and Stepanov]{chertkov2011}
Michael Chertkov, Feng Pan, and Mikhail~G. Stepanov.
\newblock Predicting failures in power grids: The case of static overloads.
\newblock \emph{IEEE Transactions on Smart Grid}, 2\penalty0 (1):\penalty0 162--172, 2011.
\newblock \doi{10.1109/TSG.2010.2090912}.

\bibitem[Nesti et~al.(2018)Nesti, Zocca, and Zwart]{nesti2018}
Tommaso Nesti, Alessandro Zocca, and Bert Zwart.
\newblock Emergent failures and cascades in power grids: A statistical physics perspective.
\newblock \emph{Physical Review Letters}, 120\penalty0 (25):\penalty0 258301, 2018.
\newblock \doi{10.1103/PhysRevLett.120.258301}.

\bibitem[Hindes et~al.(2019)Hindes, Jacquod, and Schwartz]{hindes2019}
Jason Hindes, Philippe Jacquod, and Ira~B. Schwartz.
\newblock Network desynchronization by non-{G}aussian fluctuations.
\newblock \emph{Physical Review E}, 100\penalty0 (5):\penalty0 052314, 2019.
\newblock \doi{10.1103/PhysRevE.100.052314}.

\bibitem[Dellago et~al.(1998)Dellago, Bolhuis, Csajka, and Chandler]{dellago1998}
Christoph Dellago, Peter~G. Bolhuis, F{\'e}lix~S. Csajka, and David Chandler.
\newblock Transition path sampling and the calculation of rate constants.
\newblock \emph{Journal of Chemical Physics}, 108\penalty0 (5):\penalty0 1964--1977, 1998.
\newblock \doi{10.1063/1.475562}.

\bibitem[Press{\'e} et~al.(2013)Press{\'e}, Ghosh, Lee, and Dill]{presse2013}
Steve Press{\'e}, Kingshuk Ghosh, Julian Lee, and Ken~A. Dill.
\newblock Principles of maximum entropy and maximum caliber in statistical physics.
\newblock \emph{Reviews of Modern Physics}, 85\penalty0 (3):\penalty0 1115--1141, 2013.
\newblock \doi{10.1103/RevModPhys.85.1115}.

\bibitem[Bolhuis et~al.(2021)Bolhuis, Brotzakis, and Vendruscolo]{bolhuis2021}
Peter~G. Bolhuis, Z.~Faidon Brotzakis, and Michele Vendruscolo.
\newblock A maximum caliber approach for continuum path ensembles.
\newblock \emph{The European Physical Journal B}, 94\penalty0 (9):\penalty0 188, 2021.
\newblock \doi{10.1140/epjb/s10051-021-00154-3}.

\bibitem[Bolhuis et~al.(2023)Bolhuis, Brotzakis, and Keller]{bolhuis2023}
Peter~G. Bolhuis, Z.~Faidon Brotzakis, and Bettina~G. Keller.
\newblock Optimizing molecular potential models by imposing kinetic constraints with path reweighting.
\newblock \emph{Journal of Chemical Physics}, 159\penalty0 (7):\penalty0 074102, 2023.
\newblock \doi{10.1063/5.0151166}.

\bibitem[Ho and Salimans(2022)]{ho2022}
Jonathan Ho and Tim Salimans.
\newblock Classifier-free diffusion guidance.
\newblock arXiv:2207.12598, 2022.
\newblock URL \url{https://arxiv.org/abs/2207.12598}.

\bibitem[Kim et~al.(2026)Kim, Ahn, and Chertkov]{kim2026selecting}
Sunjin Kim, Sungsoo Ahn, and Michael Chertkov.
\newblock Selecting stable sampling dynamics for compositional diffusion: A {F}eynman--{K}ac weight reduction.
\newblock arXiv:2611.29764, 2026.
\newblock URL \url{https://arxiv.org/abs/2611.29764}.

\bibitem[Haarnoja et~al.(2018)Haarnoja, Pong, Zhou, Dalal, Abbeel, and Levine]{haarnoja2018}
Tuomas Haarnoja, Vitchyr Pong, Aurick Zhou, Murtaza Dalal, Pieter Abbeel, and Sergey Levine.
\newblock Composable deep reinforcement learning for robotic manipulation.
\newblock In \emph{2018 IEEE International Conference on Robotics and Automation (ICRA)}, pages 6244--6251, 2018.
\newblock \doi{10.1109/ICRA.2018.8460756}.

\bibitem[van Niekerk et~al.(2019)van Niekerk, James, Earle, and Rosman]{vanniekerk2018}
Benjamin van Niekerk, Steven James, Adam Earle, and Benjamin Rosman.
\newblock Composing value functions in reinforcement learning.
\newblock In \emph{Proceedings of the 36th International Conference on Machine Learning}, volume~97 of \emph{Proceedings of Machine Learning Research}, pages 6401--6409, 2019.
\newblock URL \url{https://proceedings.mlr.press/v97/van-niekerk19a.html}.

\bibitem[Hunt et~al.(2019)Hunt, Barreto, Lillicrap, and Heess]{hunt2019}
Jonathan~J. Hunt, Andre Barreto, Timothy~P. Lillicrap, and Nicolas Heess.
\newblock Composing entropic policies using divergence correction.
\newblock In \emph{Proceedings of the 36th International Conference on Machine Learning}, volume~97 of \emph{Proceedings of Machine Learning Research}, pages 2911--2920, 2019.
\newblock URL \url{https://proceedings.mlr.press/v97/hunt19a.html}.

\bibitem[Sch{\"a}fer et~al.(2018{\natexlab{b}})Sch{\"a}fer, Beck, Aihara, Witthaut, and Timme]{schafer2018}
Benjamin Sch{\"a}fer, Christian Beck, Kazuyuki Aihara, Dirk Witthaut, and Marc Timme.
\newblock Non-{G}aussian power grid frequency fluctuations characterized by {L}{\'e}vy-stable laws and superstatistics.
\newblock \emph{Nature Energy}, 3\penalty0 (2):\penalty0 119--126, 2018{\natexlab{b}}.
\newblock \doi{10.1038/s41560-017-0058-z}.

\bibitem[Almada et~al.(2027)Almada, Pagnier, Goldshtein, Kazi, and Chertkov]{almada2027}
Ayrton Almada, Laurent Pagnier, Igal Goldshtein, Saif~R. Kazi, and Michael Chertkov.
\newblock Real-time stochastic assessment of dynamic {N}-1 grid contingencies.
\newblock \emph{Electric Power Systems Research}, 262:\penalty0 113614, 2027.
\newblock \doi{10.1016/j.epsr.2026.113614}.
\newblock Available online in 2026.

\bibitem[van Erven and Harremo{\"e}s(2014)]{vanerven2014}
Tim van Erven and Peter Harremo{\"e}s.
\newblock R{\'e}nyi divergence and {K}ullback--{L}eibler divergence.
\newblock \emph{IEEE Transactions on Information Theory}, 60\penalty0 (7):\penalty0 3797--3820, 2014.
\newblock \doi{10.1109/TIT.2014.2320500}.

\bibitem[Dean and Dupuis(2009)]{dean2009}
Thomas Dean and Paul Dupuis.
\newblock Splitting for rare event simulation: A large deviation approach to design and analysis.
\newblock \emph{Stochastic Processes and their Applications}, 119\penalty0 (2):\penalty0 562--587, 2009.
\newblock \doi{10.1016/j.spa.2008.02.017}.

\end{thebibliography}
\end{document}